\documentclass[journal=jpcafh,manuscript=article]{achemso}
\usepackage{longtable}
\usepackage{multirow}
\usepackage{amsmath}
\usepackage{subfigure}
\usepackage[usenames,dvipsnames]{xcolor}
\usepackage{soul}
\usepackage{bm}

\usepackage{braket}
\usepackage{amssymb}
\usepackage{siunitx}\usepackage{booktabs}
\usepackage{threeparttable}
\usepackage{multicol} \usepackage{wrapfig} \usepackage{enumitem}
\usepackage{bm} \usepackage{outlines} 
\usepackage{enumitem}
\usepackage{graphicx}
\usepackage{float}
\usepackage[normalem]{ulem}

\usepackage{siunitx}\usepackage{booktabs}
\usepackage[normalem]{ulem}
\useunder{\uline}{\ul}{}

\usepackage{xr}
\SectionNumbersOn
\author{Kham Lek Chaton}  \affiliation[University of Basel]{Department
  of Chemistry, University of Basel, Klingelbergstrasse 80 , CH-4056
  Basel, Switzerland.} \altaffiliation{These authors contributed
  equally}
\author{Silvan K\"aser} \affiliation[University of Basel]{Department
  of Chemistry, University of Basel, Klingelbergstrasse 80 , CH-4056
  Basel, Switzerland.}  \alsoaffiliation{Present Address: 
  F. Hoffmann-La Roche AG, Roche Pharma Research and Early Development, Grenzacherstrasse 124, 4070 Basel, Switzerland} \altaffiliation{These authors contributed
  equally}
\author{Klaus-Robert M\"uller} \affiliation[Technische Universität
  Berlin]{Berlin Institute for the Foundations of Learning and Data --
  BIFOLD, Germany\\ Machine Learning Group, Technische Universität
  Berlin, 10587 Berlin, Germany \\Department of Artificial
  Intelligence, Korea University, Anam-dong, Seongbuk-gu, Seoul 02841,
  Korea\\ Google Research, Berlin, Germany\\ Max Planck Institute for
  Informatics, Stuhlsatzenhausweg, 66123 Saarbr{\"u}cken,
  Germany}\email{klaus-robert.mueller@tu-berlin.de}
\author{Markus Meuwly} \affiliation[University of Basel]{Department of
  Chemistry, University of Basel, Klingelbergstrasse 80 , CH-4056
  Basel, Switzerland.}  \email{m.meuwly@unibas.ch}

\title{Interpretive Approach to Transfer Learning Molecular Potential
  Energy Surfaces}
\begin{document}
\date{\today}

\begin{abstract}
Transfer learning (TL) enables efficient construction of high-level
machine learning-based potential energy surfaces, but how it modifies
learned molecular representations remains unclear. TL from HF to
CCSD(T) for malonaldehyde proceeds through two distinct stages: first
the barrier height for the H-transfer is learned, followed by
correcting the total energy and adjusting finer details. Analysis of
the learned representations reveals physically and chemically
meaningful structure: molecular feature vector norms track changes in
total molecular energy, whereas atomic feature vectors are linked to
atomic energy contributions. More prominently, gradients of atomic
feature vector scalar products correlate with atomic forces,
connecting latent representations to chemical bonding. Scalar products
between representations of different structures further quantify
changes in local chemical environments, and individual feature
components responsible for these changes can be identified. The
approach is general and provides a systematic framework for assessing
how machine learning representations encode chemical information and
for evaluating model robustness and trustworthiness.
\end{abstract}

\section{Introduction}
Characterizing the inner workings of neural networks in applications
to Chemistry is a topic of emerging
interest.\cite{bonneau2024peering,esders2025analyzing} One reason for
this is to address and to mitigate the notorious ``black box problem''
and the interest for
explainability\cite{samek2021explaining,lapuschkin2019unmasking,kauffmann2025clever}
machine learned (ML) models are plagued with. In the context of
chemistry the question is whether such neural networks (NNs) are
primarily data representation engines or whether such models contain
human-understandable information that map on interpretable chemical
concepts. One particularly topical application of ML-based techniques
is the construction of high-dimensional potential energy surfaces
(PESs) which has gained considerable traction over the past decade or
so.\cite{unke:2021,MM.cr:2021} Prior to that, empirical energy
functions were the main representations, in particular for condensed
phase systems.\cite{cgenff}\\

\noindent
Using machine learning to represent molecular PESs goes back at least
$\sim 30$ years and
more.\cite{aronszajn:1950,doren:1995,rabitz:1996,MM.heh2:1999}
However, it was not until 2007 that a serious data-driven attempt was
made to address a real chemical problem.\cite{behler:2007} In the past
10 or so years, multiple architectures using
kernel-\cite{chmiela:2017,MM.rkhs:2017,faber:2018,MM.rkhs:2020} or
neural network-\cite{guo:2015,smith:2017,schutt:2018,MM.physnet:2019}
based approaches have been presented and the field has been
extensively reviewed
recently.\cite{manzhos:2020,unke:2021,MM.cr:2021,kaser2023neural}
Molecular PESs are used in molecular simulations for gas- or
condensed-phase processes to characterize structural, spectroscopic or
reaction-related (rates, final state distributions) observables. Their
main advantage over earlier and more common approaches based on linear
or non-linear parametrized fits is the fact that ML-based methods work
in the space of generalized function approximators whereas earlier
approaches used explicit functional dependencies that often turned out
to be not sufficiently flexible. In other words: ML-based
representations typically are considerably more accurate than methods
using empirical energy functions. On the other hand, many ML-based
approaches have difficulty extrapolating into regions not covered by
the training data (generalization problem), although exceptions
exist.\cite{MM.rkhs:2017,kaeser2024kernn} Furthermore, most ML-based
techniques are ``data hungry'' which is not such a problematic
restriction if DFT-accuracy is sought but severely limits construction
of highest-accuracy (e.g. CCSD(T)) PESs unless transfer- or
$\Delta$-learning approaches are
employed\cite{smith2019approaching,MM.tl:2022,lilienfeld:2015,bowman:2023}
or symmetries and invariances are
used.\cite{chmiela:2017,chmiela2018towards,unke2021spookynet}\\

\noindent
All ML-based approaches to computational chemistry require an
encoding, typically referred to as ``features'', which are optimized
by training on data that may include energies, forces, and/or other
molecular properties. In the present work, such features are analyzed
during and following transfer learning (TL) of machine learned
PESs. The main quests are (a) to characterize the learning progress
and process {\it per se} and (b) to ask whether ``chemical
information'' is contained in an interpretable fashion that maps onto
established chemical concepts which, ultimately and in the best of all
cases, leads to ``understanding''. Analyzing the learning involved in
the TL process {\it per se} is a particularly well-defined task
because ``only'' the parameters of a low-level model need to be
adapted to reproduce the high-level reference data.\\

\noindent
Obtaining human-understandable ``explanations'' or - even better -
``insights''\cite{schutt2018schnet,von2020exploring,keith2021combining}
into chemical phenomena from analyzing the inner machinery of machine
learning based models is one of the driving forces to pursue
``explainable artificial intelligence'' (XAI -- now more and more
popular across the sciences
\cite{montavon2018methods,gunning2019xai,samek2019explainable,holzinger2019causability,arrieta2020explainable,samek2021explaining,klauschen2024toward})
in the field of computational chemistry. Typically XAI contributes to
(1) a better understanding of what features are important for the
prediction of a data
point\cite{baehrens2010explain,bach2015pixel,samek2019explainable,samek2021explaining,binder2021morphological},
(2) a debugging of flawed machine learning
models\cite{lapuschkin2019unmasking,anders2022finding,kauffmann2025clever},
(3) removing artifactual data from the training data and (4)
understanding what models have learned and discovering novel insights
across
disciplines\cite{samek2019explainable,samek2021explaining,binder2021morphological,klauschen2024toward,keyl2025decoding,esders2025analyzing}.\\

\noindent
Application of PhysNet to the QM9 data set indicated that atomic
energy contributions of [C,H,N,O,Cl] atoms to the total molecular
energy vary over several 10 kcal/mol depending on the type and the
chemical environment of each atom.\cite{MM.nn:2018} The
quasi-continuous distribution of such energy contributions mirrors the
fact that modern empirical energy functions, such as CGenFF, work with
close to 60 different atom types for carbon
atoms.\cite{cgenff:2012,cgenff:2020,cgenff:2024} At an interpretive
level the analysis of the distribution of the energy contributions
$P(E_{\rm H})$ and $P(E_{\rm F})$ provided a rational explanation for
the chemical similarity between H- and F-atoms.\\

\noindent
Since PhysNet involves a composition of smooth functions, it is
conceivable that the underlying features are smooth functions of the
nuclear geometry as well. One of the findings for molecular PESs from
the present work is that learned atomic features change in a
continuous fashion when molecular geometry is varied. In other words,
along a molecular dynamics (MD) trajectory for which each new
structure is generated according to an evolution law (``Newton's
equations of motion'') from information rooted in the previous
structure(s), the corresponding atomic features also vary in a
continuous fashion. Concomitantly, other properties such as atomic
charges change in a continuous fashion with geometry along an MD
simulation. It is thus interesting to ask the question whether changes
in atomic features can be interpreted at a chemical level. Similarly,
two constitutional isomers of a chemical composition share
connectivities between subgroups of atoms. It is therefore meaningful
to ask whether comparison of the features from a NN-based energy
function reveal chemically interpretable information.\\

\noindent
The focus of the present work is on interpreting the information
content and evolution of atomic features arising from the training of
PESs, with particular emphasis on explaining the process
of TL at the level of atomic features. TL builds on the knowledge
acquired by solving one task to solve a new, related
task\cite{taylor2009transfer,pan2009survey}. In a chemical and
molecular simulation context this encompasses training a lower level
model on quantum chemical reference data that is rapid to evaluate
(such as Hartree-Fock), which allows to generate large data sets with
structures that span all (relevant) configuration space, followed by
TL to a considerably higher level of theory such as CCSD(T). Using
PhysNet as the NN-architecture, atomic features are learned from
minimizing a loss function including energies, forces and dipole
moments. These features depend on molecular geometry and encode the
influence of the environment on the atomic contribution to the total
energy for a given molecular structure.\cite{MM.physnet:2019} Of
course also other representations are possible and include, for
example, kernel-based methods which determine coefficients
$\vec{\alpha}$ for a kernelized representation according to
$V(\vec{R}) = \vec{\alpha}\mathbf{Q}$ where $\mathbf{Q}$ is a kernel
matrix,\cite{williams:2006,MM.rkhs:2017} whereas other approaches use
the Coulomb matrix,\cite{rupp:2012} the Spectrum of London and
Axilrod–Teller-Muto (SLATM),\cite{huang:2016} or Atom-Centered
Symmetry Functions (ACSFs),\cite{behler:2011} among others.

\section{Methods}
The molecular system under consideration for demonstrating our
findings is a H-transfer reaction in malonaldehyde. In the following,
the underlying reference data and the methods used are summarized; for
further details see supplement.\\

\noindent
{\bf Data}: The evaluations are based on low level (LL) and a transfer
learned high level (HL) PhysNet PESs for
malonaldehyde.\cite{MM.ht:2020,MM.tl:2022} The LLs of theory are
HF/cc-pVDZ and MP2/aug-cc-pVTZ and the target is
CCSD(T)/aug-cc-pVTZ. Starting from a particular LL-model the resulting
HL model at the CCSD(T) level model is abbreviated as TL$_{\rm
  LL}^{\rm CCSD(T)}$ and the corresponding TL process is $\tau_{\rm
  LL}^{\rm CCSD(T)}$. The \textit{ab initio} energy barriers for
H-transfer in malonaldehyde at the HF, MP2 and CCSD(T) level of theory
are 9.96, 2.74 and 3.89~kcal/mol, respectively.  \\

\noindent
{\bf Simple Feature Analysis}: Due to the substantial size and
complexity of PhysNet, many possibilities for studying features and
parameters exist. As a starting point, the feature vectors
$\mathcal{F}$ (i.e. the output) of each of the five interaction blocks
are evaluated (see red circle in
Figure~\ref{sifig1:physnet_architecture}). This particular location was
chosen for the readout as the interaction block couples the features
$\mathcal{F}_i$ of each atom $i$ with the features $\mathcal{F}_j$ of
all atoms $j$ within the cutoﬀ distance $r_{\rm cut}$ through message
passing, but any other location could be chosen instead. In the
present work, the atomic feature vectors have a length of 128 and the
molecular (concatenated) feature has length 9 x 128, see supporting
information. For the simple feature analysis, scalar products
$\mathcal{P}_{ij} =\left< \mathcal{F}_i, \mathcal{F}_j \right>$ and
the feature magnitude $|\mathcal{F}|$ are analyzed.\\

\noindent 
{\bf Ensemble Feature Analysis}: A complementary feature analysis was
carried out as follows. First, $M$ structures were extracted from a
finite-temperature MD simulation using the final model TL$_{\rm
  HF}^{\rm CCSD(T)}$. For this, 500 geometries were extracted at
regular intervals from a 100 ps MD simulation. For each of the 500
structures, the feature vectors $\mathcal{F}_i \, (i = 1,\dots,10^6)$
were extracted where $i = 1$ corresponds to the model trained at the
HF-level and $i = 10^6$ to the transfer-learned model at the CCSD(T)
level, which served as the reference.\\

\noindent
For the Spearman analysis, first the matrices $\mathbf{R}^{(N)}$ were
constructed as
\begin{equation}
\mathbf{R}^{(N)} =
\begin{pmatrix}
1 & \mathcal{P}_{12} & \cdots & \mathcal{P}_{1M} \\
\mathcal{P}_{21} & 1 & \cdots & \mathcal{P}_{2M} \\
\vdots & \vdots & \ddots & \vdots \\
\mathcal{P}_{M1} & \mathcal{P}_{M2} & \cdots & 1
\end{pmatrix}.
\end{equation}
where $\mathcal{P}_{ij}=\left< \mathcal{F}_i, \mathcal{F}_j \right>$
are scalar products between feature vectors corresponding to
structures $i$ and $j$ for given values of $N$ which is the step along
the transfer learning procedure. The elements of the upper triangular
matrix were then written as a column vector
\begin{equation}
y =
\begin{bmatrix}
    \mathcal{P}_{12} \\
    \mathcal{P}_{13} \\
    \vdots \\
    \mathcal{P}_{1M} \\
    \mathcal{P}_{23} \\
    \vdots \\
    \mathcal{P}_{M-1M}
\end{bmatrix}
\label{matrix_b}
\end{equation}
for a given value of $N$. The Spearman correlation coefficient $\rho$
was then determined between $y^{(N)}$ and $y^{(10^6)}$. For this, the
two rank-ordered vectors were constructed and
$\rho(y^{(N)},y^{(10^6)})$ was computed using the python packages
NumPy\cite{harris:2020.numpy} and
SciPy\cite{virtanen:2020.scipy}. Alternatively, the scalar product
$\sigma$ between the entries of the triangular matrix
$\mathbf{R}^{(N)}$ and $\mathbf{R}^{(10^6)}$ was determined according
to $\sigma(y^{(N)},y^{(10^6)}) = \langle y^{(N)},y^{(10^6)}
\rangle$.\\

\section{Results}
In the following, the transfer learning process is analyzed in the
context of several well-established procedures in chemistry. These
include minimum-energy pathways (energetically favorable reaction
routes), normal modes (experimental observables in infrared and Raman
spectroscopy), and molecular dynamics simulations (time evolution of
molecular structures through numerical integration of Newton’s
equations of motion).\\

\subsection{Transfer Learning Corrects the Barrier Height First}
During transfer learning $\tau_{\rm HF}^{\rm CCSD(T)}$ the total
energy is learned after $N \sim 1000$ TL steps. Following this, only
random fluctuations around the mean absolute error of the energies
(MAE$(E)$) with amplitude $< 0.5$ kcal/mol are observed (Figure
\ref{sifig2:mae.tl}A). On the other hand, MAE$(F)$ and MAE$(\mu)$
require considerably more training to converge. For the molecular
dipole moment (orange trace) $N \sim 2 \times 10^5$ optimization steps
are required whereas for the forces continued improvement is observed
out to $N = 10^6$ optimization steps (Figure \ref{sifig2:mae.tl}B).\\

\begin{figure}[h!]
    \begin{center}
    \includegraphics[width=1.0\textwidth]{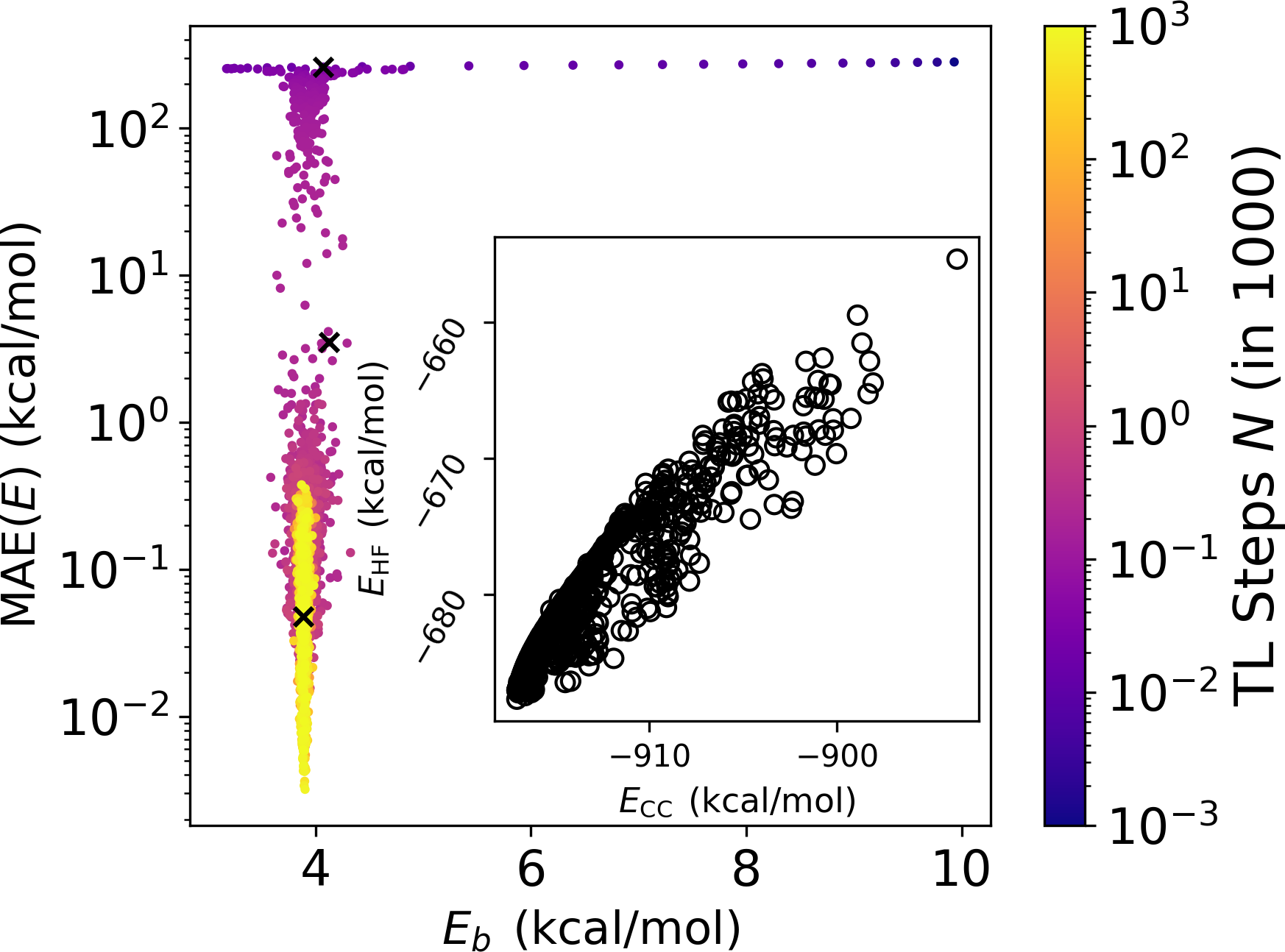}
    \caption{The energy barrier for H-transfer as a function of the
      MAE($E$) on a separate test set along $\tau_{\rm HF}^{\rm
        CCSD(T)}$. The value of $E_b$ is first adjusted from 10 to
      $\sim 4$ kcal/mol. Next, the systematic shift between the HF and
      CCSD(T) energies is accounted for, see also Figure
      \ref{sifig4:P_E}. Note that the reference energies are given with
      respect to free atoms to obtain the correct behaviour for full
      dissociation. The black $\times$ symbols mark $N = 18$, $N =
      212$, and $N = 10^6$, respectively. The two former correspond to
      the first two dips in the change of the atomic features given in
      Figure~\ref{sifig5:tl-features}. This analysis was repeated for
      $\tau_{\rm MP2}^{\rm CCSD(T)}$ for malonaldehyde and for a
      different system in Figures~\ref{sifig8:tl.mp2} and
      \ref{sifig9:tl.mp2.va}.}
    \label{fig1:barrier.tl}
    \end{center}
\end{figure}

\noindent
Figure \ref{fig1:barrier.tl} shows the height of the H-transfer barrier
and the test set MAE($E$) depending on the progress of TL. For the
first 10 to 20 steps, the barrier height $E_{\rm b}$ decreases
from 10 kcal/mol (which is the height at the Hartree-Fock level of
theory) to $\sim 4$ kcal/mol. At this stage the
MAE$(E)$ is still $\sim 260$ kcal/mol. For the next 200 steps the
MAE$(E)$ decreases to $\sim 4$ kcal/mol without appreciably changing
the value of $E_{\rm b}$, see also Figure \ref{sifig4:P_E}. After $N =
10^6$ the MAE$(E)$ decreased to $5 \times 10^{-2}$ kcal/mol which is a
typical value for a PhysNet PES.\cite{MM.fad:2022}\\

\noindent
For the particular system considered in the present work -
malonaldehyde - hydrogen transfer between the two oxygen atoms is
chemically speaking a particularly interesting process. The height of
the barrier is decisive for the rate of H-transfer and the tunneling
splitting which is an experimental observable. The tunneling splitting
is exquisitely sensitive to the height and the width of the barrier
and has been the subject of intensive
experimental\cite{firth1991tunable,baba1999detection} and
computational studies in the
past.\cite{bowman:2008,baumann2026exact,richardson2011ring,MM.tl:2022}
It was shown that CCSD(T)-level quality PESs are required for
quantitative studies.\\

\noindent
Since the total energy $E_{\rm tot}$ for a given structure consists of
$E_{\rm NN}$ and the electrostatic contribution, $E_{\rm elec}$, it is
also of interest to consider the two contributions separately, see
blue and black traces in Figure \ref{sifig3:no_elec_7}. For $\tau_{\rm
  HF}^{\rm CCSD(T)}$, $E_{\rm NN}$ decreases monotonically whereas the
contribution of $E_{\rm elec}$ first decreases until $N \sim 200$
after which it raises again. At the final step, the contribution of
$E_{\rm elec}$ is smaller than during the early stages of TL. In other
words, the learning process must pass through a phase during which the
relative importance of $E_{\rm elec}$ to $E_{\rm tot}$ is continuously
readjusted and reduced. Hence, it will be of interest to subsequently
contrast models trained {\em with} and {\em without} electrostatic
contributions in the loss function.\cite{MM.physnet:2019}\\

\subsection{Transfer Learning is a Two-Step Process for HF$\rightarrow$CCSD(T)}

\begin{figure}[h!]
\centering
\includegraphics[width=1.0\textwidth]{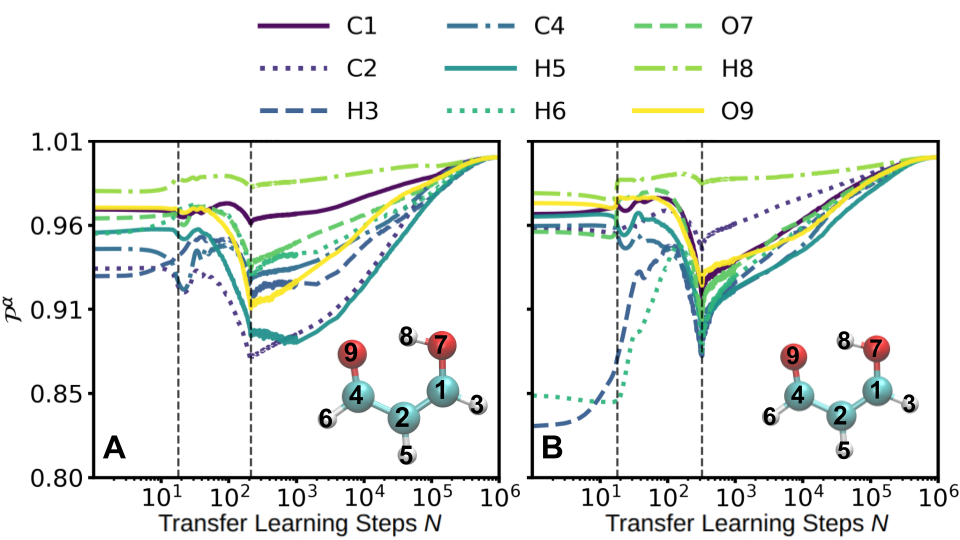}
\caption{Rate of change of the atomic feature vectors of MinA (last
  module) for $\tau_{\rm HF}^{\rm CCSD(T)}$ for the model trained with
  (panel A) and without electrostatics (panel B). The ``change'' of
  the features $\mathcal{F}$ is measured as the scalar product between
  the feature at step $N$ of TL and the final model ($N = 10^6$),
  which serves as a reference. The two vertical black dashed lines
  correspond to the two dips in similarity for atom H8 (Hydrogen
  involved in the H-transfer). The first dip for $N = 18$ coincides
  with the first time the model predicts the correct barrier height
  for HT, see the cross ($\times$) in Figures \ref{sifig7:no_elec_3}
  and \ref{sifig13:no_elec_4}. A second dip was observed for $N = 212$
  and $N = 321$ for $E_{\rm elec}$ = $\textbf{T}$ and $E_{\rm elec}$ =
  $\textbf{F}$, respectively. See also Figures \ref{sifig5:tl-features}
  and \ref{sifig6:tl-features2}.}
\label{fig2:tl-features}
\end{figure}

\noindent
Following the learning process in atomic feature space provides deeper
insights. Atomic feature vectors $\mathcal{F}^{\alpha}$ (length 128
for atom $\alpha$) were extracted after the output layer of M5 and
processed. One possibility is to consider the similarity of
$\mathcal{F}_N$ at a particular TL step $N$ for a selected structure
(MinA optimized with TL$_{\rm HF}^{\rm CCSD(T)}$) with respect to a
reference feature vector $\mathcal{F}_{\rm ref}$, which was chosen to
be $N = 10^6$. Hence, the atom-wise scalar product
$\mathcal{P}^{\alpha} = \langle \mathcal{F}_N^{\alpha},
\mathcal{F}_{\rm ref}^{\alpha} \rangle$ for atom $\alpha$ was followed
as a function of the TL steps $N$, see Figures \ref{fig2:tl-features}A
and \ref{sifig5:tl-features} (magnification). This provides
information about the necessary changes in the feature vectors to
accommodate the differences when exposing a LL-PES to new information
from the HL calculations. In other words, TL can be visualized as a
rotation/dilation in feature space induced by including new
information from a higher level of quantum chemical theory.\\

\noindent
Depending on the atom considered the minimum value of
$\mathcal{P}^{\alpha}$ differs. The maximum misalignment varies
between $\mathcal{P}^{\rm C1} = 0.88$ and $\mathcal{P}^{\rm H8} =
0.98$ for a model trained with electrostatic contributions. It is
noted that the maximum misalignment for TL$_{\rm HF}^{\rm CCSD(T)}$
occurs at the same value of $N = 212$ for TL with and without
electrostatics, see Figure \ref{sifig6:tl-features2}. Furthermore, the
{\it rate} at which the features approach their final values depends
on the atom considered. For the transferring H8, $\mathcal{P}^{\rm H8}
\sim 1$ for $N \sim 10^5$ whereas, \textit{e.g.}, $\mathcal{P}^{\rm
  H5} < 1$ until $N = 5 \times 10^5$. In all cases, however,
$\mathcal{P}^{\alpha} (N)$ increases monotonically after two ``dips''
at $N \sim 20$ and $N \sim 200$, see Figure \ref{fig1:barrier.tl}
(crosses) and in Figure \ref{fig2:tl-features}A (black dashed
lines).\\

\noindent
Quantitatively, when reducing $E_{\rm b}^{\rm HF} = 9.96$ kcal/mol to
$E_{\rm b}^{\rm CCSD(T)} = 3.89$ kcal/mol during the first $\sim 20$
training steps, the $\mathcal{P}^{\alpha}$ change by up to 7 \%. On
the other hand, for $10^1 \leq N \leq 10^3$, the MAE$(E)$ reduces by
two orders of magnitude whereas $\mathcal{P}^{\alpha}$ change by up to
12 \%. The remaining $\sim 10^6$ optimization steps in the TL
procedure refine the feature to keep $E_{\rm b}^{\rm CCSD(T)}$ at the
desired value while reducing the MAE$(E)$ by another two orders of
magnitude, see Figure \ref{fig1:barrier.tl}. It should, however, be
noted that beyond $N = 10^3$ learning steps minimization of the loss
function is driven by the contribution of the forces and the molecular
dipole to the total loss, see Figure \ref{sifig2:mae.tl}.\\

\noindent
The energy distributions for $E_{\rm NN}$, $E_{\rm elec}$, and $E_{\rm
  tot} = E_{\rm NN} + E_{\rm elec}$ shown in Figure
\ref{sifig3:no_elec_7} indicate that the maximum misalignment for
atom-wise feature vectors coincide with the lowest contribution of
$E_{\rm elec}$ to $E_{\rm tot}$. To verify, whether there is a
relationship between training with or without the electrostatic
contribution included in the loss function, one transfer learning was
carried out without electrostatics included. The atom-wise alignment
of the feature vectors is reported in Figure
\ref{fig2:tl-features}B. Qualitatively, the same behaviour for all
$\mathcal{F}^{\alpha}$ is found. Hence, the two-phase learning for MA
and TL$_{\rm HF}^{\rm CCSD(T)}$ is independent of whether or not
electrostatic contributions are included in the training.\\

\subsection{Features Change Along Transfer Learning}
Adjustment of the value of $E_b$ requires minor feature vector
realignments (Figure \ref{fig2:tl-features} $(1 \leq N \leq 20)$),
followed by rapid changes in most $\mathcal{P}^{\alpha}$ (up to $N
\sim 200$). Although i) a stochastic optimizer (Adam) was used for
optimizing the weights and biases of PhysNet, and ii) the
corresponding value of the loss function is stochastic as well (see
Figure \ref{sifig2:mae.tl}), the features along $\tau_{\rm HF}^{\rm
  CCSD(T)}$ change typically in a gradual and continuous fashion.\\

\begin{figure}[h!]
\centering
\includegraphics[width=0.7\textwidth]{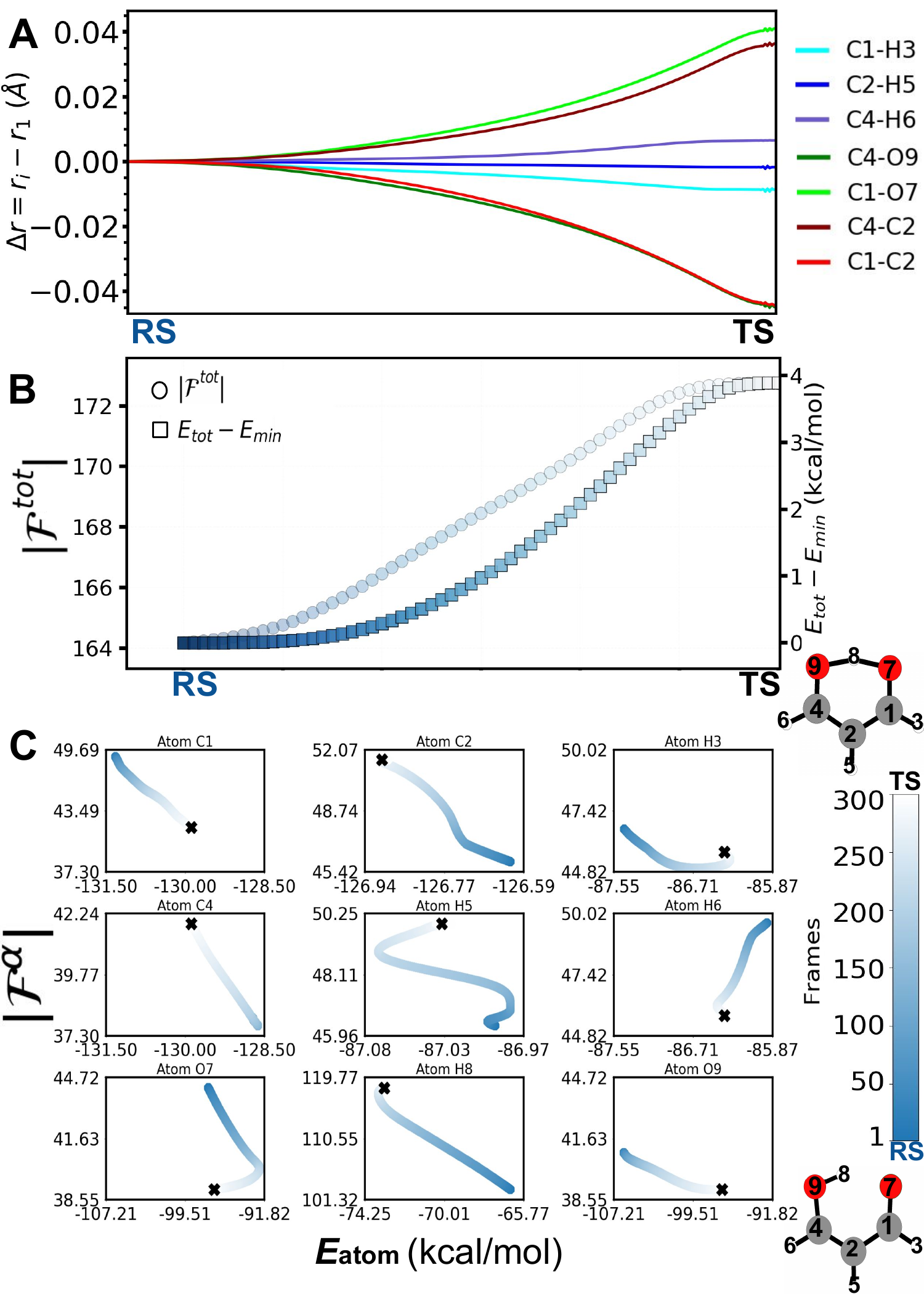}
\caption{Relationship between the magnitude of the learned feature
  vectors $|\mathcal{F}|$ and the energies predicted by the TL$_{\rm
    HF}^{\rm CCSD(T)}$ neural network PES along the MEP. Panel A:
  change for selected bond lengths relative to the RS. Panel B: total
  molecular feature magnitude $\mathcal{F}_{\rm tot}$(left $y-$axis)
  and the predicted total molecular energy (right $y-$axis) versus the
  progression from RS to TS. Panel C: Correlation between the per-atom
  feature vector magnitude $|\mathcal{F}^{\alpha}|$ and the
  corresponding predicted atomic energy contribution. The color bar
  encodes the geometry index along the hydrogen-transfer MEP,
  progressing from RS (index 1) to the TS (index 300). Results for the
  HF model $(N = 1)$ are given in Figure \ref{sifig10:mep-feature}.}
\label{fig3:mep-feature}
\end{figure}

\noindent
Both training approaches exhibit dips for $\mathcal{P}^{\alpha}$ near
$N = 20$ and 200 TL steps, coinciding with the $E_b$ reaching its
CCSD(T) reference and the convergence of ${\rm MAE}(E)$, respectively
(Figure \ref{sifig13:no_elec_4}). Despite substantial differences in
the initial $\mathcal{P}^{\rm H3}(N=1)$ and $\mathcal{P}^{\rm
  H6}(N=1)$ between models trained with $E_{\rm elec} = \mathbf{T}$
and $\mathbf{F}$, these dips occur at comparable TL steps. Notably, H3
and H6 also exhibit the largest feature vector realignments and were
previously found to undergo pronounced electron-density fluctuations
during H-transfer in MA.\cite{schutt2019unifying} Although ${\rm
  MAE}(E)$ stabilizes by $N \sim 10^2$ (Figure
\ref{sifig13:no_elec_4}), $\mathcal{P}^{\alpha}$ continues to
increase, often monotonically, over the following $\sim 10^6$ TL
steps. This readjustment affects all atoms to varying degrees, being
smallest for H8 and largest for H5.\\

\noindent
The magnitude of the total molecular feature vector, $|
\mathcal{F_{\rm tot}} |$, varies smoothly along the MEP and closely
follows the energy profile, see Figure \ref{fig3:mep-feature}B, suggesting
that it reflects changes in total energy. From RS to TS, the C1–C2
bond contracts, acquiring partial double-bond character, while C2–C4
elongates, becoming predominantly a single bond (panel A).\\

\begin{figure}[h!]
  \centering
  \includegraphics[width=1.0\textwidth]{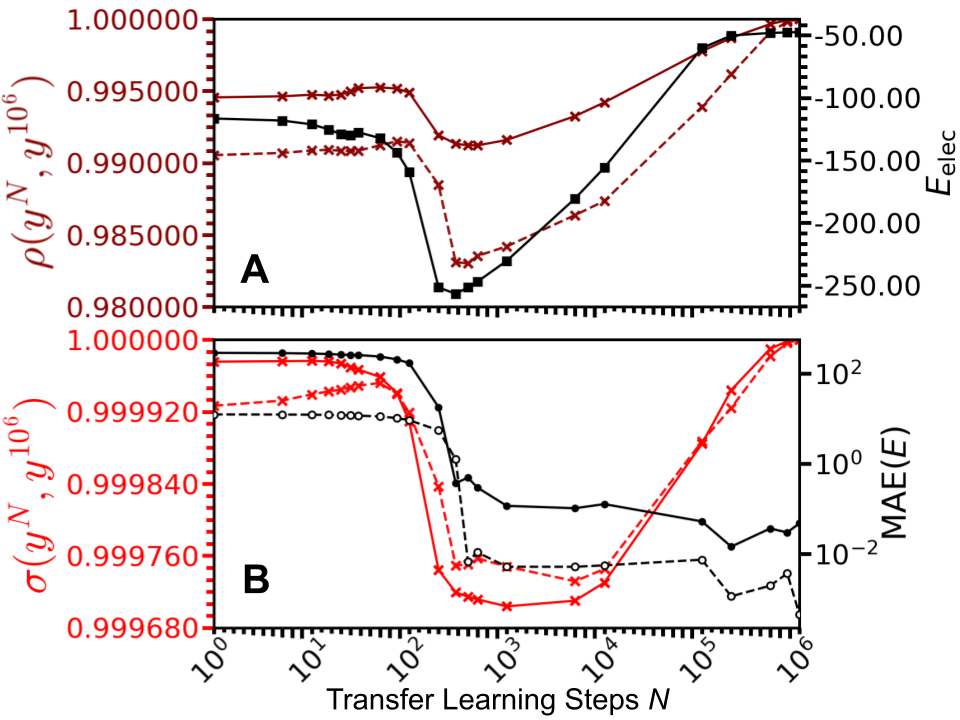}
\caption{Evolution of the M5 representation similarity for TL$_{\rm
    HF}^{\rm CCSD(T)}$, evaluated relative to the feature vector for
  $N = 10^{6}$ using 500 structures extracted from the NN-PES CCSD(T)
  MD trajectory. Panel A: Spearman correlation coefficient illustrated
  in dark-red crosses, $\rho(y^{(N)},y^{(10^6)})$, for models trained
  with $E_{\mathrm{elec}}=\mathbf{T}$ (solid line) and without
  $E_{\mathrm{elec}}=\mathbf{F}$ (dashed line) electrostatics,
  respectively. The RHS $y-$axis reports electrostatic energy
  (squares, in kcal/mol) for $E_{\mathrm{elec}}=\mathbf{T}$. For
  $E_{\mathrm{elec}}=\mathbf{F}$ there is no electrostatic
  contribution. Panel B: the scalar product
  $\sigma(y^{(N)},y^{(10^6)})$ illustrated in red crosses for models
  with $E_{\mathrm{elec}}=\mathbf{T}$ (solid line) and
  $E_{\mathrm{elec}}=\mathbf{F}$ (dashed line), respectively. The RHS
  $y-$axis reports ${\rm MAE}(E)$ (in kcal/mol) on the test set for
  $E_{\mathrm{elec}}=\mathbf{T}$ (filled circle, solid line) and
  $E_{\mathrm{elec}}=\mathbf{F}$ (open circle, dashed line),
  respectively.}
\label{fig4:similarity}
\end{figure}

\noindent
Next, the molecular feature vectors were analyzed for an ensemble of
500 structures along $\tau_{\rm HF}^{\rm CCSD(T)}$. For this ensemble
of structures the Spearman correlation coefficient
$\rho(\mathcal{F}\mu_j, \mathcal{F}\mu_{\rm ref})$ and the scalar
product $\sigma = \langle y^{\mu_j} | y^{\mu_{\rm ref}} \rangle$ were
analyzed, see Methods. This was done by using the features after M1 to
M5, see Figures \ref{fig4:similarity} and
\ref{sifig14:spear-cos-allmod}. Starting from values of $\rho \lesssim
1$, the Spearman coefficient slowly increases before reaching a first
maximum at $N \sim 200$. Beyond that, the similarity measure decreases
abruptly to reach a minimum around $N \sim 500$, after which it
increases over the next ca. $10^6$ TL steps to reach $\rho = 1$. This
is qualitatively mirrored by the electrostatic contribution to the
total energy (black). However, given that $\rho$ for models trained
with $E_{\rm elec} = \mathbf{T}$ and $\mathbf{F}$ behave in a
comparable fashion clarifies that the behaviour of $\rho$ is genuinely
linked to the training and is not a consequence of including or
excluding electrostatic contributions in the loss function. This is
also consistent with the findings from Figure
\ref{fig2:tl-features}.\\

\noindent
The scalar product for the ensemble of structures is reported in
Figure \ref{fig4:similarity}B. For the models trained with $E_{\rm
  elec} = \mathbf{T}$ and $\mathbf{F}$ (red crosses with solid and
dashed line), $\sigma$ behaves slightly differently for $1 < N <
60$. The associated ${\rm MAE}(E)$ behaves in a broadly comparable
fashion, although the initial ($10^2$ vs. $10^1$) and final ($10^{-2}$
vs. $10^{-3}$) values differ by up to an order of magnitude. The
atomic charges for training with $E_{\rm elec} = \mathbf{T}$ (Figure
\ref{sifig15:charges} left column) gradually and monotonically change
towards their final values whereas for $E_{\rm elec} = \mathbf{F}$
most atomic charges go through a learning phase ($10^2 < N < 10^3$) in
which they move away from their initial values. Interestingly, the two
final models $(N = 10^6)$ feature identical charges.\\

\subsection{Atomic Features Respond Non-trivially to Structural Changes}
{\it Minimum Energy Path:} Similar to changes in $| \mathcal{F_{\rm
    tot}} |$ along the MEP, the individual atomic feature vector
magnitude $| \mathcal{F^{\alpha}} |$ can be followed, see Figure
\ref{fig3:mep-feature}C. It is found that this relationship is more
variable than for $| \mathcal{F_{\rm tot}} |$. Atoms C2 and H8 provide
illustrations for this. Moving from RS (dark blue) towards TS (cross),
$E_a^{\rm C2}$ changes by fractions of a kcal/mol whereas $|
\mathcal{F}^{\rm C2} |$ changes by 15 \% and the two are related in an
approximately antilinear fashion. For H8, on the other hand, $E_a$ and
$| \mathcal{F}^{\rm H8} |$ are also antilinearly related but change by
10 \% and 20 \%, respectively.\\

\noindent
For the symmetry-related atoms H3 and H6, $E_a^{\rm H3}$ and $|
\mathcal{F}^{\rm H3} |$ are initially anticorrelated along the RS-TS
path, whereas the relationship becomes predominantly positive along
TS–PS (represented by H6 due to symmetry). While $E_a^{\rm H3}$
changes by only $\sim 1$ \% ($\sim 1$ kcal/mol), $| \mathcal{F}^{\rm
  H3} |$ changes by up to $\sim 10$ \% along RS–TS and by nearly 20 \%
along TS–PS. Thus, changes in atomic feature vector lengths correlate
with atomic energy contributions, but the relationship is not
one-to-one.\\

\noindent
The same analysis for the HF NN-PES $(N = 1)$ in Figure
\ref{sifig10:mep-feature}C reveals differences which reflect the two
different levels of quantum chemical theory used (HF
vs. CCSD(T)). Considering atoms H3 and H6 again, the relationship
between $E_a^{\rm H3}$ and $| \mathcal{F}^{\rm H3} |$ changes compared
with Figure \ref{fig3:mep-feature}C. On the other hand, for atoms such
as C1, C2, C4, and H8 the overall relationship between $E_a^\alpha$
and $| \mathcal{F}^{\alpha} |$ for the two models is comparable.  \\

\begin{figure}[h!]
\centering
\includegraphics[width=1.0\textwidth]{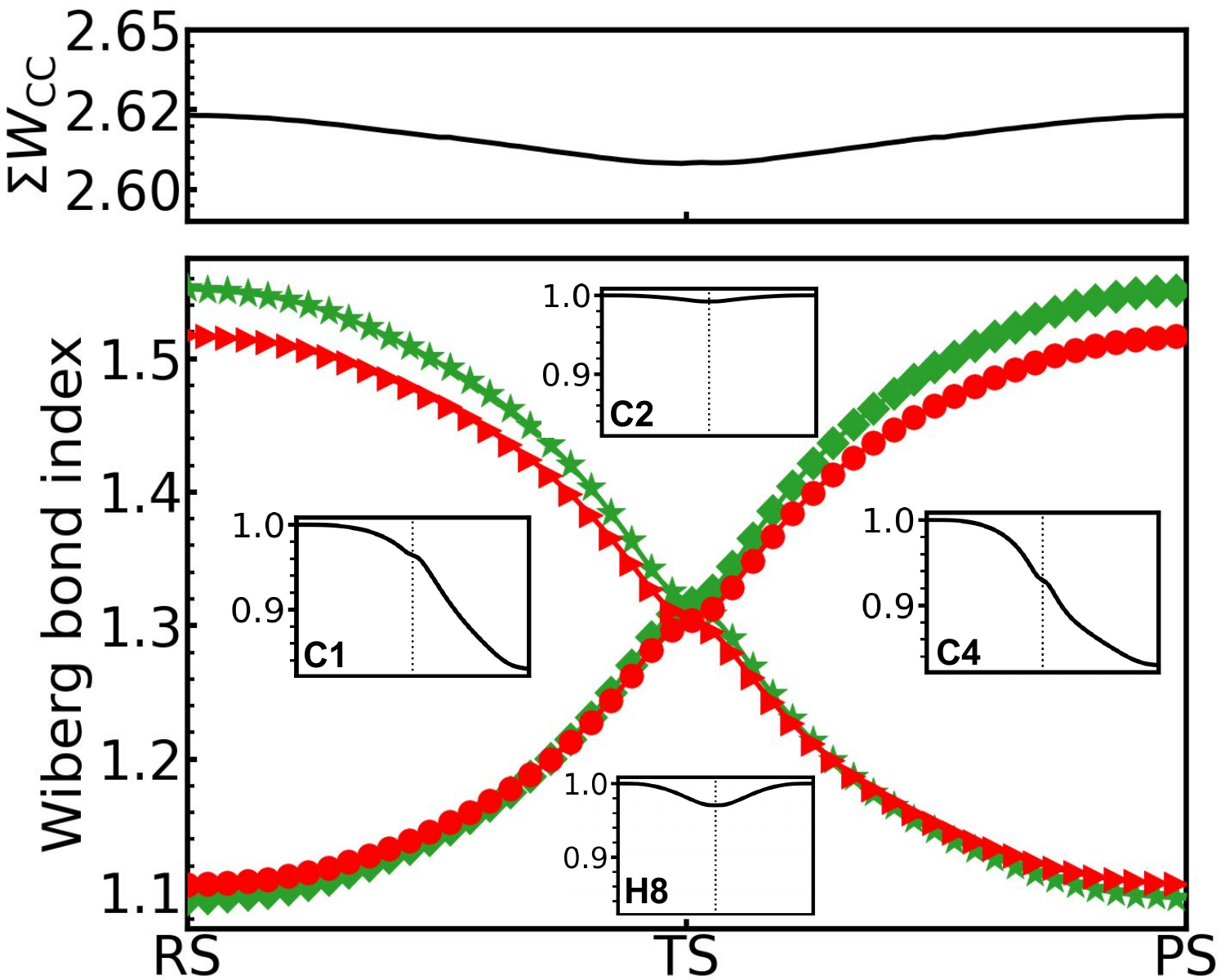}
\caption{Main panel: Change in the bond orders of the CC (red) and
  CO-bonds (green, main view) together with the scalar products
  $\mathcal{P} = \langle \mathcal{F}_{\rm RS} \mathcal{F}_{i} \rangle$
  for atomic feature vectors for frame $i$ between RS and PS
  (insets). Top panel: The sum of Wiberg bond orders for the CC-bonds
  changes insignificantly between RS and PS. The scalar products shown
  in the insets can be interpreted as rotations of the feature
  vectors. For C2 and H8 the minimum value of $\mathcal{P}$
  corresponds to rotation angles of $\sim 10^\circ$ whereas for C1 and
  C4 they reach $\sim 30^\circ$. Legend: C1-C2 (circle), C2-C4
  (triangle), C1-O7 (star), and C4-O9 (diamond)) }
\label{fig5:bondorder-features}
\end{figure}

\noindent
{\it Bond-order analysis:} A chemical property directly related to
changes in the bond length is ``bond order''. For this, Wiberg bond
indices (WBIs)\cite{Wiberg:1968} were obtained from NBO 7.0 analysis
using the density matrix expressed in the orthonormal natural atomic
orbital (NAO) basis.\cite{Weinhold:1985,Weinhold:2019,NBO7} The
results for the CC- and CO-bonds are reported in Figure
\ref{fig5:bondorder-features}. For the transition between the reactant
and the transition structure (RS$\rightarrow$TS) the CC- and CO-bonds
change between partial single- and partial double-bond character,
depending on the position of the transferring hydrogen atom, see
Figures \ref{fig5:bondorder-features} and \ref{sifig16:wiberg},
respectively. For the TS the bond orders are identical for all four
bonds as is required by symmetry, which was also found for double
proton transfer in formic acid dimer.\cite{MM.fad:2022}\\

\noindent
The variation in the bond lengths (Figure \ref{sifig17:wiberg-bonds})
reflect adjustments in the bond orders. The associated changes in the
orientation of the feature vectors (scalar product $\mathcal{P}^\alpha
= \langle \mathcal{F}_{\rm RS}^\alpha \mathcal{F}_i^\alpha \rangle$)
for the carbon and oxygen atoms $\alpha$ are reported in Figure
\ref{sifig18:wiberg-features}. They show that for atom C2 the feature
vectors remain largely parallel, since changes in bonding on the left
and on the right of the atom balance each other. Interestingly, the
actual entries in $\mathcal{F}^{\rm C2}$ do change as a function of
structure, see Figures \ref{sifig19:wiberg-features-dist} and
\ref{sifig20:wiberg-diff} but in a fashion that maintains the relative
direction of $\mathcal{F}_i^{\rm C2}$ parallel to $\mathcal{F}_{\rm
  RS}^{\rm C2}$ along the MEP.\\

\noindent
Contrary to that, feature vectors for the two adjacent carbon atoms C1
and C4 gradually change by 1/3 of the MEP (geometry 100), except for
the feature vectors of M1 which remain almost parallel throughout,
though. This differs considerably from oxygen atoms O7 and O9 which
are directly involved in HT. For these two atoms, the feature vectors
in all modules diverge after $\sim 100$ geometries away from the
RS. Later modules in PhysNet iteratively propagate and refine local
atomic information which also encode increasingly higher-order
many-body interactions and may reflect the changes described so far.\\

\noindent
Overall, it is found that changes in C–C and C–O bond orders along the
MEP are reflected in rotations of the corresponding atomic feature
vectors (Figure \ref{fig5:bondorder-features}). For C1, H-transfer
changes the C1–C2 bond from partial single to partial double and the
C1–O7 bond in the opposite direction, accompanied by a feature vector
rotation of nearly $30^\circ$. Symmetry-related C4 exhibits the
reverse behaviour. In contrast, the largely concerted changes in C2–C1
and C2–C4 bond orders leave the overall bonding environment of C2
nearly unchanged, resulting in a rotation of only $\sim 5^\circ$
(Figure \ref{fig5:bondorder-features}, inset). Thus, the scalar
products $\mathcal{P}_{i,j}^{\alpha} = \langle
\mathcal{F}_{i}^{\alpha}, \mathcal{F}_{j}^{\alpha} \rangle$ appear to
encode changes in the local chemical environment.\\

\noindent
Finally, the signed and unsigned perpendicular components of feature
vectors relative to the RS were determined for atoms C1 and C4 along
the MEP. Figure \ref{sifig22:perpendicular-features} shows that
individual of the 128 components of $\mathcal{F}^{\rm C1}$ and
$\mathcal{F}^{\rm C4}$ contribute appreciably to the total change. For
example, entry 87 describes 15 \% of the total change, followed by
entry 60 (5.5 \%). The first 5 largest entries contribute $\sim 30$ \%
of the feature change. Therefore, it is possible to identify
individual entries in $\mathcal{F}^{\alpha}$ that describe changes in
the chemical environment and in particular in chemical bonding a
particular atom $\alpha$ is involved in.\\

\noindent
{\it Structures from MD simulations:} Next, perturbed structures away
from the MEP were considered. As a prelude to arbitrarily distorted
structures along an MD simulation, feature changes along a particular
normal mode were analyzed. These results are summarized in the
SI. Broadly speaking, they show that when chemical bonds are
compressed the features of atoms involved in the bond can vary
greatly, whereas for bond elongations this is not the case, see Figure
\ref{sifig21:feature-nm}.\\

\noindent
For the feature analysis of arbitrarily perturbed molecular
structures, configurations were taken from part of an MD simulation
featuring one H-transfer. Figure \ref{sifig23:lae.vs.time2} analyzes the
relationship between $E_a^{\rm C1, O7, H8}$ and $\mathcal{F}^{\rm C1,
  O7, H8}(t)$ for each module M1 to M5. The magnitudes of $E_a$ for
all atoms are largest in M1, up to one order of magnitude greater than
in M2 to M5. For atom C1 in M1 an approximately anti-linear
relationship between $E_a$ and feature magnitude $\mathcal{F}(t)$ is
observed whereas for atoms O7 and H8 the shapes are more
variable. Regarding their average, $\langle E_a \rangle$, in M1 they
range from --250 kcal/mol to 220 kcal/mol, with considerable
spread. For modules M2 to M5, the values of $\langle E_a \rangle$
decrease progressively and the sign of $E_a$ can change as well. For
atom H8 in modules M2 to M5 there is a more or less pronounced,
quasi-antilinear relationship between $E_a$ and $\mathcal{F}(t)$,
whereas for the other two atoms no such patterns are found in any of
the modules (except for C1 in M1).\\

\begin{figure}[h!]
    \begin{center}
    \includegraphics[width=0.99\textwidth]{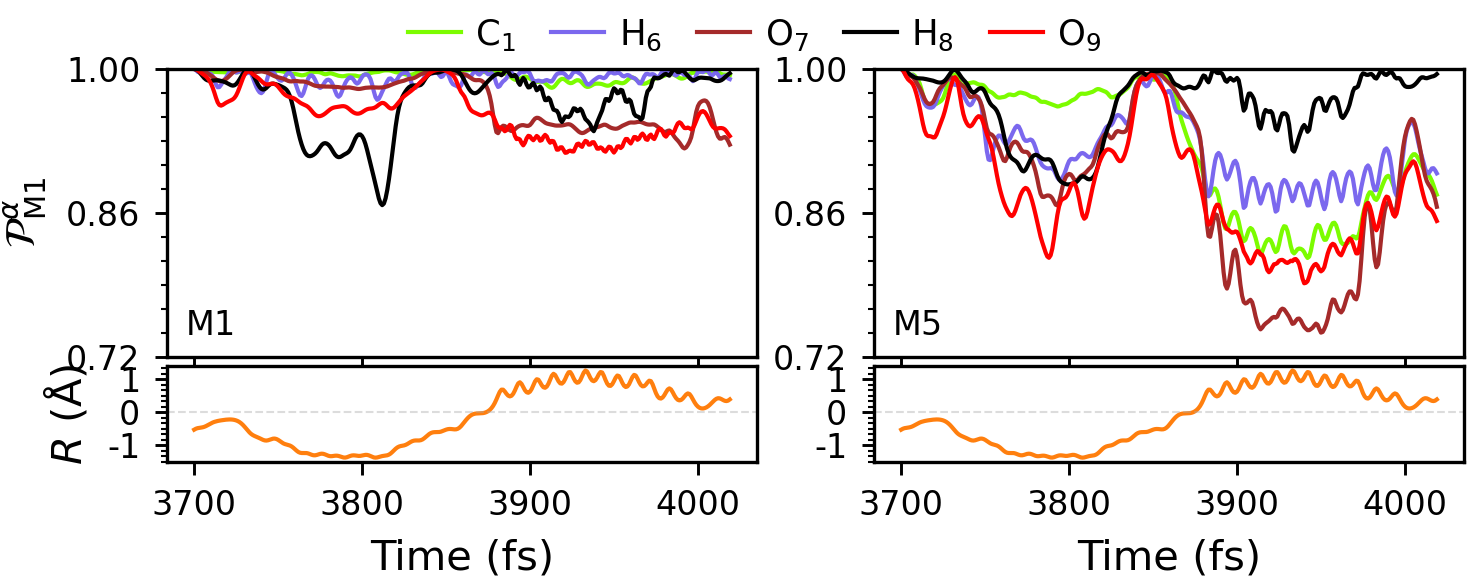}
    \caption{Scalar product $\mathcal{P}^{\alpha} =  \langle
      \mathcal{F}^{\alpha}(t_0),\mathcal{F}^{\alpha}(t) \rangle$
      between feature vectors of the reference structure (chosen to be
      at $t_0 = 3700$~fs) and the instantaneous structure $(t > t_0)$
      along the trajectory for one proton transfer reaction. Modules
      M1 and M5 as labelled. The blue trace $R(t) = d({\rm H}8, {\rm
        O}7) - d({\rm H}8, {\rm O}9)$. Traces for atoms with
      negligible deviation of the scalar product from 1 (parallel
      feature vectors) were omitted for clarity. For all modules see
      Figure \ref{sifig24:dp_vs_time}.}
    \label{fig6:md.features}
    \end{center}
\end{figure}

\noindent
Following the scalar product between feature vectors of the reference
structure (chosen to be at $t=3700$~fs) and the instantaneous
structure along the trajectory shows clear differences for the
different modules depending on the atom considered, see Figures
\ref{fig6:md.features} and \ref{sifig24:dp_vs_time}. For C1 and H6 the
early modules (M1 and M2) feature $\mathcal{P}^{{\rm C1, H6}} \sim 1$
but larger angles between feature vectors develop for M3 to M5. For
the transferring hydrogen atom H8 and in all modules, $\langle
\mathcal{F}^{\rm H8}{\mathbf(t)},\mathcal{F}_{\rm ref}^{\rm H8}
\rangle$ deviates most from $\mathcal{P}^{{\rm H8}} \sim 1$ for $R
\sim -1$ \AA\/ (shortest $d({\rm H8, O7})$ and longest $d(\rm{H8,O9})$
and then returns to $\mathcal{P}^{{\rm H8}} \sim 1$ during HT (at $t
\sim 3850$ fs).  On the other hand, scalar products for O7 and O9
change throughout all the modules. Most remarkably, for modules M3 to
M5, $\langle \mathcal{F}{\mathbf(t)},\mathcal{F}_{\rm ref} \rangle$
for the two oxygen atoms (red, brown) and H6 (blue) picks up the
high-frequency vibration after H-transfer which is also seen in
$R(t)$. The same is observed in M5 for all other atoms except for C2
and H5 (not displayed). \\

\noindent
Next, the magnitude of the atomic feature vectors
$|\mathcal{F}^{\alpha}(t)|$ is considered, see Figure
\ref{sifig25:mag.vs.time}. For the transferring hydrogen atom H8
magnitudes are largest compared with all other atoms in each module
and follow the same pattern for $|\mathcal{F}(t)|$. For atom H6 (and
H3 due to symmetry) in modules M3 to M5 the magnitudes change in
concert with $R(t)$. The high-frequency component of $\mathcal{F}(t)$
is independent on $R(t)$ and appears at a frequency of $\sim
3000$~cm$^{-1}$, which is typical for a CH-stretch frequency. For atom
C2, $\mathcal{F}(t)$ picks up the temporal change of H8 for modules M4
and M5 whereas for modules M1 to M3 this effect is minor. The slow
variation in $|\mathcal{F}^{\rm H8}(t)|$ corresponds to a frequency of
$\sim 220$ cm$^{-1}$ which reflects the O--O gating motion in
malonaldehyde at 240 cm$^{-1}$ to 280 cm$^{-1}$, depending on the
level of theory used.\cite{MM.ht:2020,hamm:2012} This pattern is
superimposed on multiple atomic $|\mathcal{F}^{\alpha}(t)|$ in the
different modules $[\alpha/{\rm M}n]$ and reflects changes in local
chemical bonding, including [O$_7$/M1,M2,M5], [O$_9$/M1,M2,M5],
[C1,C2/M4].\\

\section{Discussion and Conclusion}
Machine learning models have become an important tool for modeling
quantum properties of matter. Over the years a wide range of
successful architectures has evolved e.g.~for learning molecular
energy functions,\cite{unke:2021} predicting quantum properties across
chemical compound space,\cite{von2020exploring} modeling chemical
reactions,\cite{MM.cr:2021,keith2021combining} or performing molecular
dynamics simulations.\cite{noe2020machine,MM.charmm:2024} The question
to what extent such trained models have embodied physical properties
by learning in order to be predictive is still subject to ongoing
research and debate.\cite{bonneau2024peering,esders2025analyzing}\\

\noindent
An approach pursued in the present work is to dissect model properties
through the use of explainable
AI\cite{samek2019explainable,samek2021explaining} to improve human
understanding of {\em how} an architecture solves a modeling task and
what chemical properties are indeed embodied.\cite{schutt2018schnet}
Specifically, studying TL the present work analyzes what (new)
properties are being learned when performing such a transfer from a
lower (HF) to a higher (CCSD(T)) level of quantum chemical theory
along the learning process. For the system considered - malonaldehyde
- the correct barrier height is modelled first, followed by refining
further details of the PES. A comparable behaviour, albeit less
pronounced, is found for TL from MP2 to CCSD(T) for the
acetaldehyde$\leftrightarrow$vinyl alcohol system. After $\sim 20$
TL-steps the barrier height was learned (Figure \ref{sifig11:tl.mp2.va-prop}) which is accompanied by
only moderate changes in the atomic feature vectors (Figure
\ref{sifig12:tl.mp2.va-feature}). Following this, the model is further
refined without, however changing $E_{\rm b}$. The smaller changes
incurred for the acetaldehyde$\leftrightarrow$vinyl alcohol system
reflect the proximity of the MP2 method relative to CCSD(T) compared
with HF which is a much greater approximation to the true underlying
PES.\\

\noindent
Moreover, the model representation provides insight into how proton
transfer is encoded at different levels of theory. While the magnitude
of the molecular feature vector reflects changes in total energy,
atomic feature vector magnitudes do not necessarily correlate with
atomic energy contributions. These also depend on whether the model
was trained with (blue) or without (red) forces (Figure
\ref{sifig26:aec-mep}), highlighting the limited physical significance
of their individual values. This ambiguity is inherent in
decompositions of the total molecular energy into atomic
contributions, $E_{\rm tot} = \sum_{\alpha} E^{\alpha}$, which are
non-unique.\cite{horn:2016}\\

\noindent
Deviations from simple correlations between atomic energy
contributions and feature vector magnitudes reflect changes in the
local chemical environment, primarily governed by chemical
bonding. Indeed, bond-order changes along the MEP are mirrored in the
alignment of the corresponding atomic feature vectors (Figure
\ref{fig5:bondorder-features}). It should, however, be stressed that
machine learned models for chemistry do not ``know about chemical
bonds'' {\it per se}. Furthermore, gradients of atomic feature vectors
appear to reflect the forces acting on individual atoms (Figure
\ref{sifig27:feature-force}), providing an additional link between
learned representations and molecular interactions. Analysis of
individual feature vector components reveals that 30 \% of the total
change is captured by only 4 \% of the entries (Figure
\ref{sifig22:perpendicular-features}). This suggests the possibility
of selectively modifying feature vectors to influence the chemical
behaviour predicted by trained models.\\

\noindent
In summary, it is found that $\tau_{\rm HF}^{\rm CCSD(T)}$ and
$\tau_{\rm MP2}^{\rm CCSD(T)}$ for MA and VA$\leftrightarrow$AA is a
two-step process. TL for MA reveals that the length of the molecular
feature vector encodes changes in total energy, whereas the length of
atomic feature vectors are only moderately related to atomic energy
contributions. Rather, the gradient of the scalar product of atomic
feature vectors is a measure of chemical bonding. Scalar products
involving feature vectors for two different structures for a single
atom encode the magnitude of changes in the chemical environment of
this atom. Finally, it is possible to identify individual entries in
the feature vectors that contribute most to describing changes in the
chemical environment.\\

\noindent
The proposed analysis method is readily usable also beyond
malonaldehyde or TL, see the accompanying jupyter notebook with
instructions. In fact, the techniques employed here show a viable and
systematic path to study and interpret how well model properties and
model representations reflect chemical intuition. We consider this an
important step when testing a ML model's robustness and
trustworthiness\cite{lapuschkin2019unmasking,kauffmann2025clever} in
reflecting molecular properties.

\section*{Acknowledgment}
This work has been financially supported by the Swiss National Science
Foundation (200021-117810, 200020-188724), the University of
Basel. This work was in part supported by the German Ministry for
Education and Research (BMBF) under Grants 01IS14013A-E, 01GQ1115,
01GQ0850, 01IS18025A, 031L0207D, 01IS18037A, and BIFOLD24B and by the
Institute of Information \& Communications Technology Planning \&
Evaluation (IITP) grants funded by the Korea government (MSIT)
(No. 2019-0-00079, Artificial Intelligence Graduate School Program,
Korea University and No. 2022-0-00984, Development of Artificial
Intelligence Technology for Personalized Plug-and-Play Explanation and
Verification of Explanation).  \\

\section*{Supporting Information}
The supporting material reports additional feature analyses, training
results for vinylalcohol and acetaldehyde training. Two movies
illustrate changes in the barrier height together with changes in the
overall shape of the PES along TL$_{\rm HF}^{\rm CCSD(T)}$. The third
movie shows changes in the bond order together with associated
  changes in atomic feature vectors for one H-transfer along an
MD-trajectory.\\

\section*{Data Availability}
Relevant source data and evaluation files for the present results are
available at \url{https://github.com/MMunibas/xai}. A jupyter notebook
generating the figures in the main MS together with a set of
instructions is available \url{https://github.com/MMunibas/xai} as
well.

\clearpage

\renewcommand{\thepage}{S\arabic{page}}
\renewcommand{\thetable}{S\arabic{table}}
\renewcommand{\thefigure}{S\arabic{figure}}
\renewcommand{\theequation}{S\arabic{equation}}
\renewcommand{\thesection}{S\arabic{section}} 
\setcounter{figure}{0}  
\setcounter{section}{0}  
\setcounter{table}{0}
\setcounter{page}{1}

\section*{Supporting Material}

\section{PhysNet Neural Network}
PhysNet is a message-passing high-dimensional neural network (HDNN)
for constructing molecular potential energy surfaces (PESs) from {\it
  ab initio} reference data.\cite{MM.physnet:2019} The input consists
of the nuclear charges $\{Z_i\}$ (chemical identity of the atoms) and
Cartesian coordinates $\{\mathbf r_i\}$ of the atoms. The architecture
is designed to respect the translational, rotational, and
permutational invariances required for molecular energies.\\

\noindent
Each atom $i$ is initially represented ("featurized") by a learnable
element-specific embedding $\mathbf{x}_i^{(0)} = \mathbf{e}_{Z_i}$,
which is iteratively refined through a sequence of interaction
modules. Information from neighbouring atoms $j$ within a cutoff
radius $r_{\mathrm{cut}}$ is transferred by message passing. Pairwise
distances $r_{ij}=|\mathbf r_i-\mathbf r_j|$ are expanded in radial
basis functions
\begin{equation}
 g_k(r_{ij}) =
 \phi(r_{ij})
 \exp\!\left[
 -\beta_k\left(e^{-r_{ij}}-\mu_k\right)^2
 \right],
\end{equation}
where $\phi(r)$ is a smooth cutoff function. Since the representation
depends only on interatomic distances and neighbour contributions are
summed, rotational, translational, and permutation invariance are
automatically satisfied.\\

\noindent
The interaction modules transform the atomic feature vectors through
residual blocks and learned messages from the chemical
environment. Schematically, an update can be written as
\begin{equation}
 \mathbf{x}_i^{(l+1)}
 =
 \mathbf{u}^{(l)}\odot\mathbf{x}_i^{(l)}
 +
 \mathbf{W}^{(l)}
 \sigma\!\left(\mathbf{v}_i^{(l)}\right)
 + \mathbf{b}^{(l)},
\end{equation}
where $\mathbf{v}_i^{(l)}$ contains the environment-dependent message,
$\odot$ denotes element-wise multiplication, and PhysNet uses the
shifted-softplus activation $\sigma(x)=\ln(1+e^x)-\ln 2$. Multiple
modules (5 in the present work) progressively refine the embeddings.\\

\begin{figure}
\begin{center}
\includegraphics[width=1.0\textwidth]{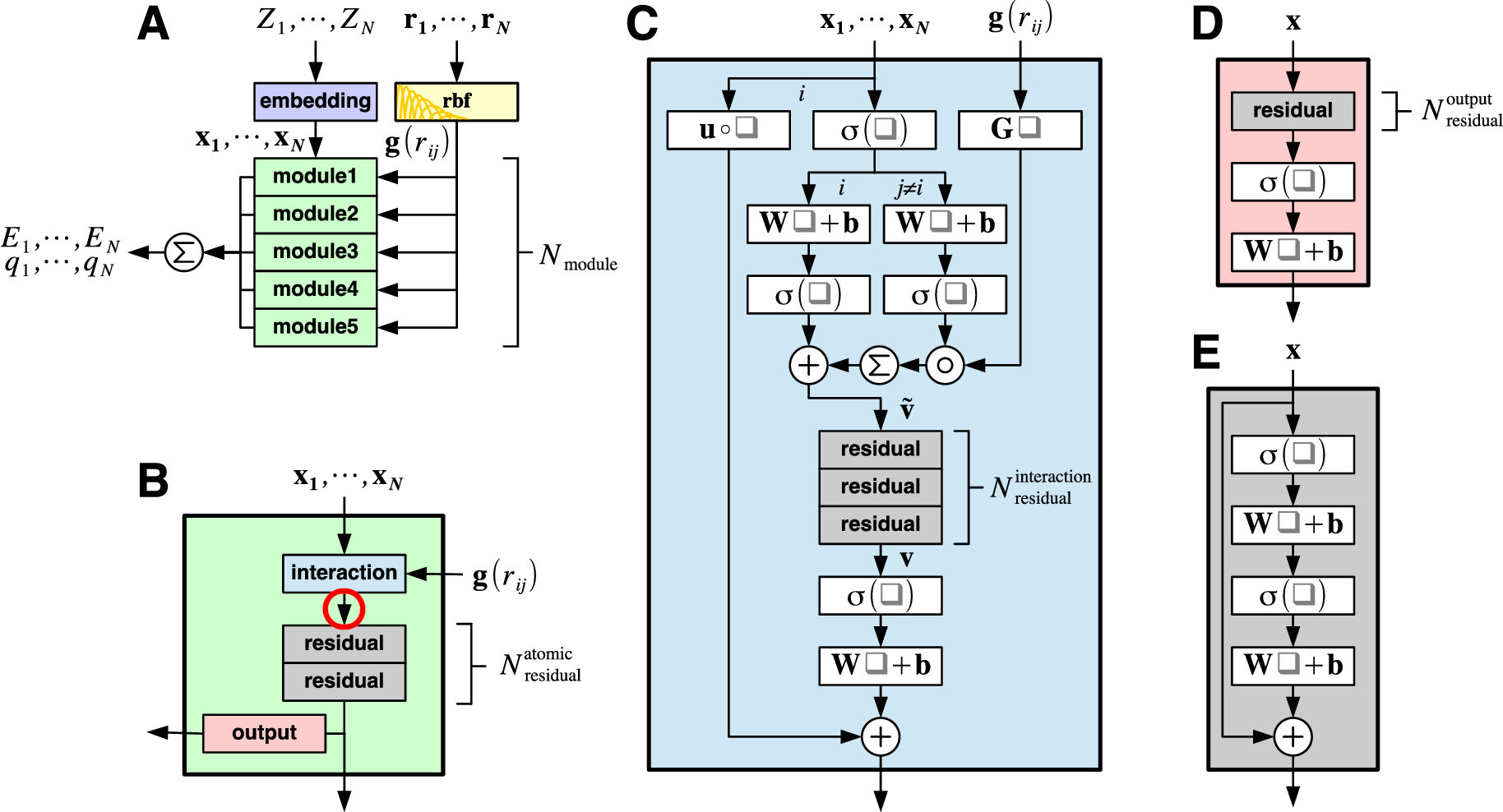}
\caption{PhysNet Architecture\cite{MM.physnet:2019}. The red circle
  marks where the atomic features are extracted.}
\label{sifig1:physnet_architecture}
\end{center}
\end{figure}

\noindent
Output blocks generate atomic energy contributions $E_i$ and, in the
full PhysNet model, atomic partial charges $q_i$. The short-range
contribution to the molecular energy is additive,
\begin{equation}
    E_{\mathrm{short}}=\sum_{i=1}^{N} E_i .
\end{equation}
A central feature of PhysNet is the possibility to explicitly
incorporate known long-range physics. The total energy can therefore
be written as
\begin{equation}
 E =
 \sum_i E_i
 + k_e\sum_i\sum_{j>i}
   \tilde q_i\tilde q_j\,\chi(r_{ij})
 + E_{\mathrm{D3}},
\end{equation}
where $\chi(r)$ is a damped Coulomb kernel that approaches $1/r$ at
long distance and $E_{\mathrm{D3}}$ is an optional dispersion
correction. The predicted charges are corrected to exactly reproduce
the total molecular charge $Q$,
\begin{equation}
 \tilde q_i =
 q_i-\frac{1}{N}
 \left(\sum_j q_j-Q\right).
\end{equation}
These charges also yield the molecular dipole moment,
\begin{equation}
    \boldsymbol{\mu}=\sum_i \tilde q_i\,\mathbf r_i .
\end{equation}

\noindent
Forces acting on the atoms, which are required for MD simulations, are
obtained through automatic differentiation,
\begin{equation}
    \mathbf F_i=-\frac{\partial E}{\partial\mathbf r_i}.
\end{equation}
Training simultaneously against reference energies and forces
therefore constrains both the PES and its gradients. The present work
uses five interaction modules, atomic feature vectors of length $128$,
$64$ radial basis functions, and a cutoff of
$r_{\mathrm{cut}}=10~\text{\AA}$.\\

\clearpage
\section{Additional Graphics}

\begin{figure}[h]
    \begin{center}
    \includegraphics[width=1.0\textwidth]{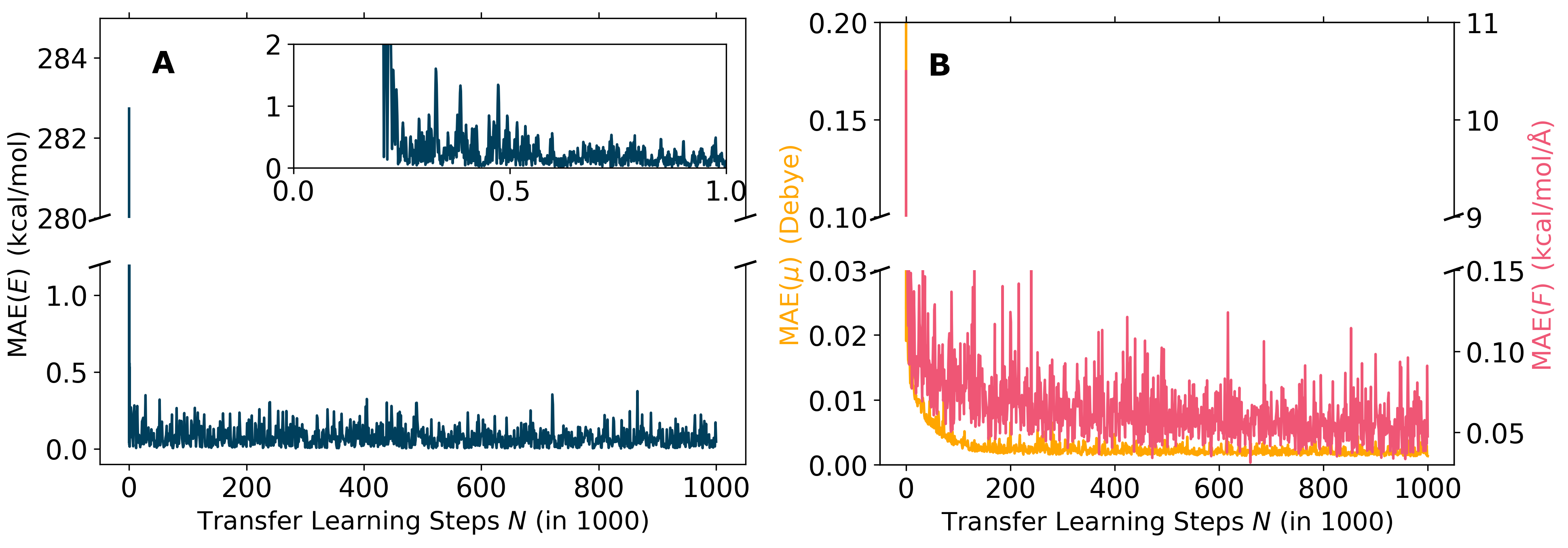}
    \caption{Out of sample errors on energies, dipole moments and
      forces along $\tau_{\rm HF}^{\rm CCSD(T)}$. The energy is
      learned within $N \sim 1000$ steps. The dipole moment and forces
      require more training steps.}
    \label{sifig2:mae.tl}
    \end{center}
\end{figure}

\begin{figure}[h!]
\centering \includegraphics[width=1.05\textwidth,
  height=0.45\textheight]{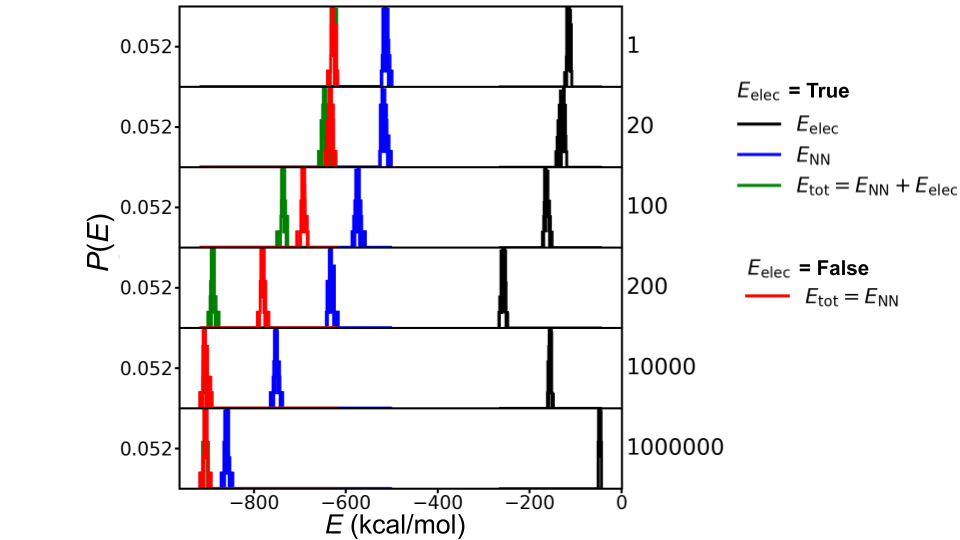}
\caption{Distribution of energy for structures from an MD simulation
  (Langevin Dynamics for 100 ps with a timestep of 1 fs at 600 K)
  using checkpoints (annotated) along $\tau_{\rm HF}^{\rm
    CCSD(T)}$. Energies were determined for 1000 structures from a set
  of 10,000 structures extracted at regular intervals. For $E_{\rm
    elec}=\mathrm{T}$ the total energy (green) consists of
  contributions $E_{\rm NN}$ (blue) and $E_{\rm elec}$ (black) whereas
  for $E_{\rm elec}=\mathrm{F}$ the only contribution is $E_{\rm NN}$
  (red).}
  \label{sifig3:no_elec_7}
\end{figure}

\begin{figure}[h!]
\centering \includegraphics[width=1.0\textwidth,
  height=0.45\textheight]{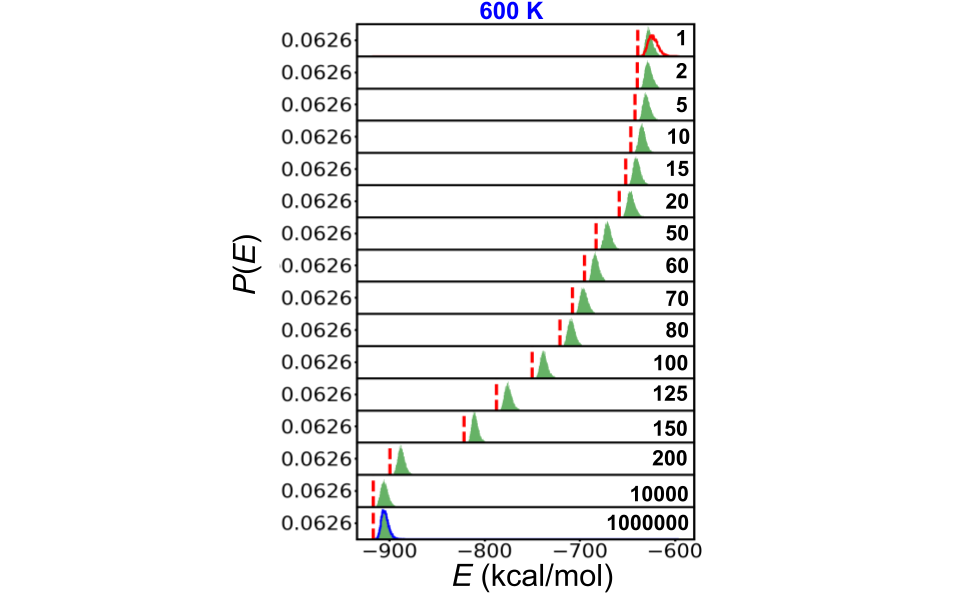}
\caption{Distribution of energy $P(E_{\rm NN})$(green) for structures in MD
  simulation run using CPs between CP1 and CP$10^6$ using TL$_{\rm
    HF}^{\rm CCSD(T)}$ with Langevin Dynamics for 100 ps with timestep
  of 1 fs at 600 K. Energies were determined for 10,000 structures,
  extracted at regular intervals. The red histogram for CP1 are
  energies determined by CP1 on structures extracted from an
  MD-simulation run using CP$10^6$ and vice-versa for the blue
  histogram. Decomposition of the total energy $E_{\rm tot} = E_{\rm
    NN} + E_{\rm elec}$ is reported in Figure \ref{sifig3:no_elec_7}
  and discussed further below.}
\label{sifig4:P_E}
\end{figure}

\begin{figure}[h!]
    \begin{center}
    \includegraphics[width=1.0\textwidth]{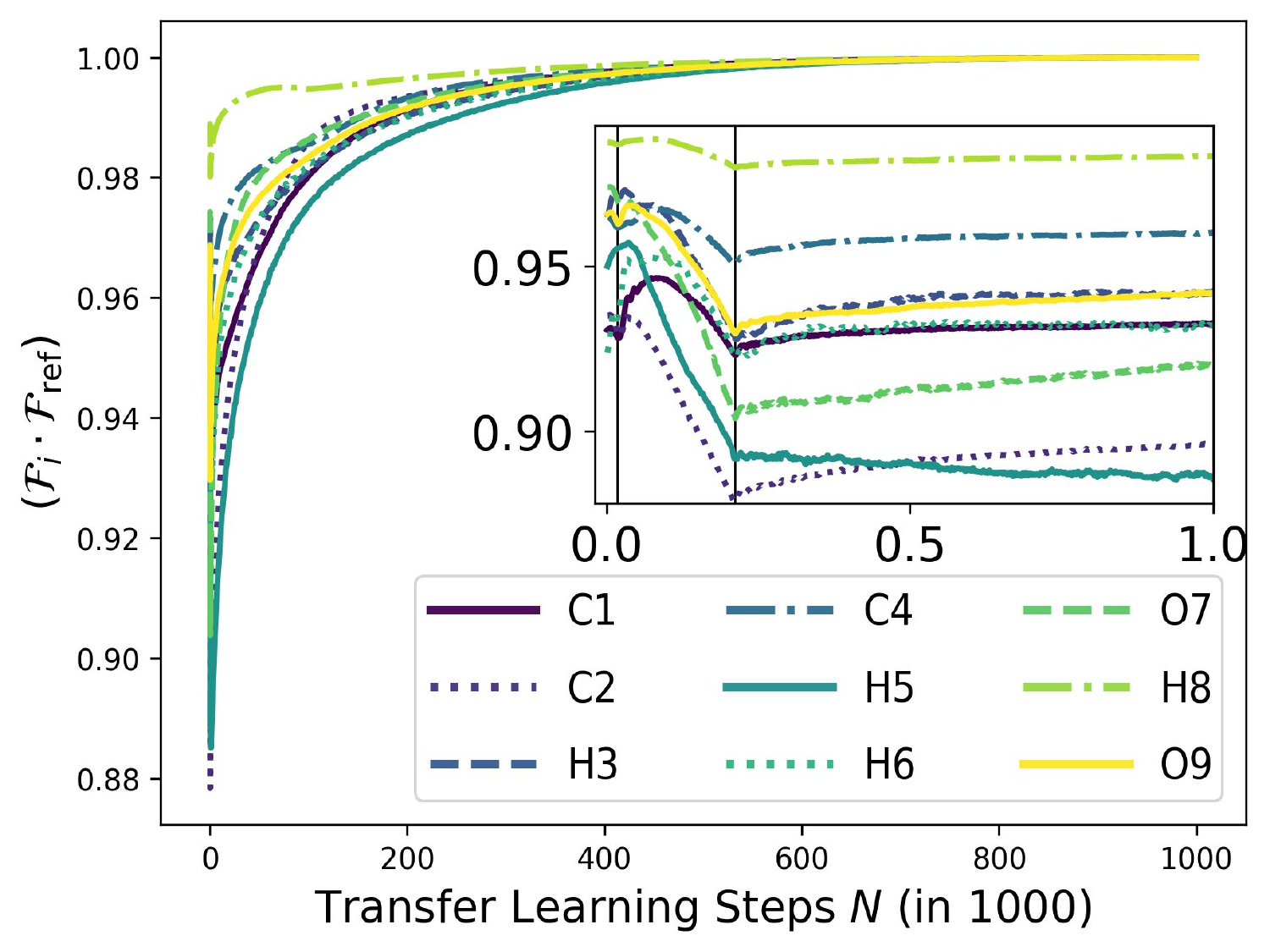}
    \caption{Rate of change of the atomic feature vectors (MinA, last
      module M5) during the transfer learning for TL$_{\rm HF}^{\rm
        CCSD(T)}$ with $E_{\rm elec}=T$. The ``change'' of the
      features $\mathcal{F}$ is measured as the scalar product of the
      feature at step $N$ of TL with the final model, which serves as
      reference. While the feature of atom H8 (the transferring
      H-atom) does only require little adjustments, strongest
      adjustments are required for C2 and H5. It is also interesting
      to note, the similarity first decreases. The two black lines
      correspond to the two first dips in similarity and it is
      noteworthy that the first dip roughly corresponds to the step
      where the barrier for hydrogen-transfer has been corrected to
      the correct range (see $\times$ symbols in
      Figure~\ref{fig1:barrier.tl}). See also Figure
      \ref{fig2:tl-features}.}
    \label{sifig5:tl-features}
    \end{center}
\end{figure}

\begin{figure}[h!]
\centering
\includegraphics[width=1.0\textwidth]{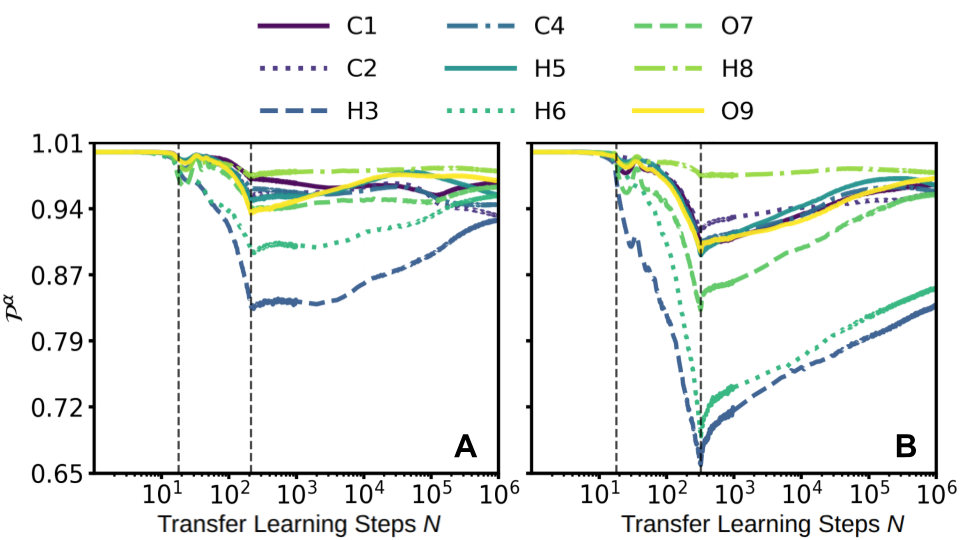}
\caption{Rate of change of the atomic feature vectors (MinA, last
  module) for TL$_{\rm HF}^{\rm CCSD(T)}$ with (panel A) and without
  electrostatics (panel B). The ``change'' of the features
  $\mathcal{F}$ is measured as the scalar product between the feature
  at step $N$ of TL and the first model ($N = 1$), which serves as a
  reference. The two vertical black dashed lines correspond to the two
  dips in similarity for atom H8 (Hydrogen involved in the
  H-transfer). The first dip for $N = 18$ coincides with the first
  time the model predicts the correct barrier height for HT, see the
  cross ($\times$) in Figures \ref{sifig7:no_elec_3} and
  \ref{sifig13:no_elec_4}. A second dip was observed for $N = 212$ and
  $N = 321$ for $E_{\rm elec}$ = $\textbf{T}$ and $E_{\rm elec}$ =
  $\textbf{F}$, respectively. See also Figure
  \ref{sifig5:tl-features}.}
\label{sifig6:tl-features2}
\end{figure}

\begin{figure}[h!]
\centering \includegraphics[width=1.0\textwidth,
  height=0.4\textheight]{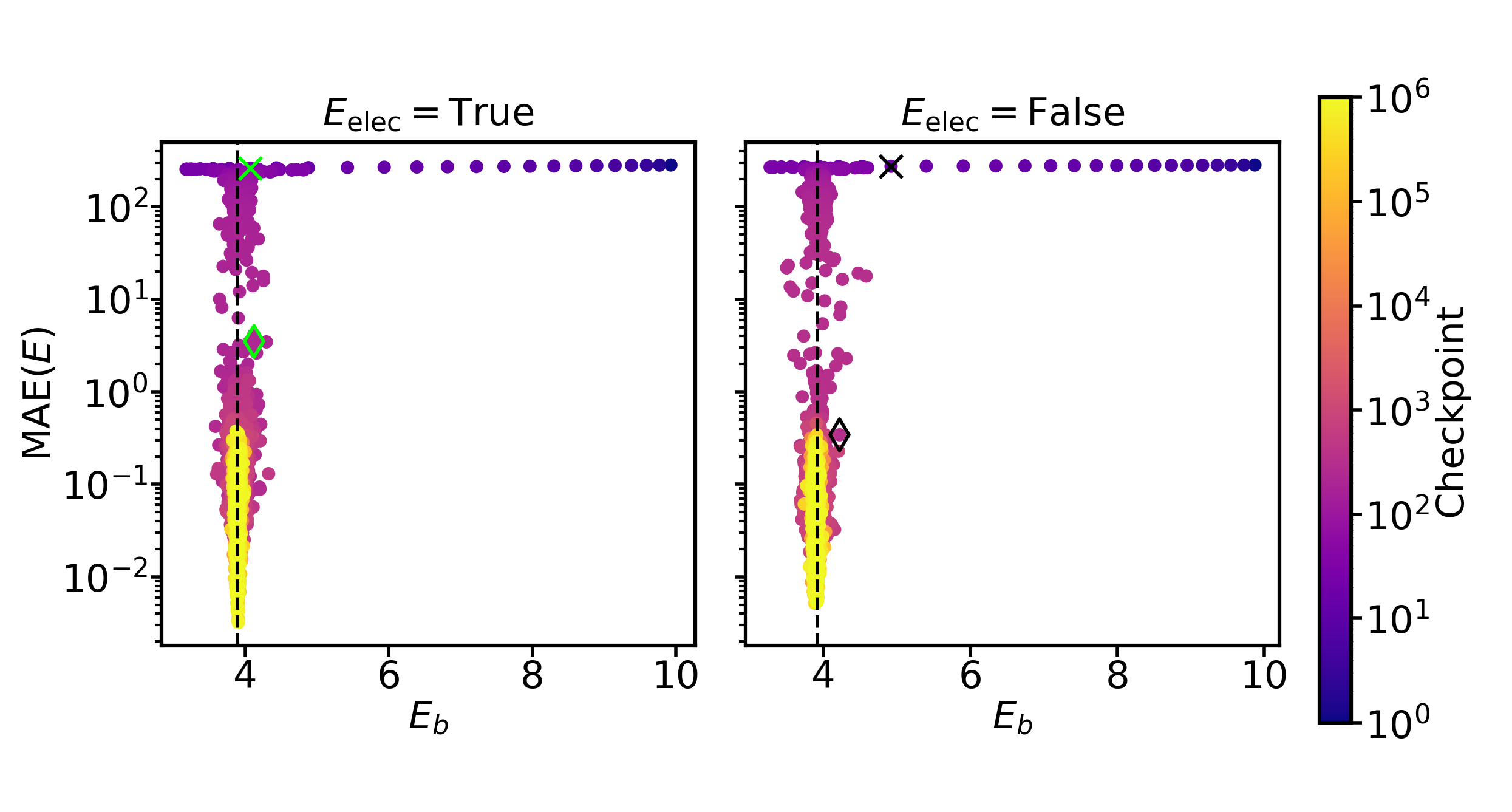}
\caption{Correlation between energy barrier $E_{\rm b}$ for H-transfer
  and ${\rm MAE}(E)$ along TL$_{\rm HF}^{\rm CCSD(T)}$. Left for
  $E_{\rm elec} = \bf{T}$ and right for $E_{\rm elec} = \bf{F}$. The
  $\times-$symbol corresponds to checkpoint 18 (first dip in the
  scalar product analysis along the TL steps for both cases, see first
  vertical dashed line in Figure~\ref{fig2:tl-features}). The
  $\Diamond-$symbol corresponds to the second dip at checkpoints 212
  and 321 in Figure \ref{fig2:tl-features}, for $E_{\rm elec} = \bf{T}$
  and $E_{\rm elec} = \bf{F}$, respectively.}
\label{sifig7:no_elec_3}
\end{figure}

\begin{figure}[h!]
    \begin{center}
    \includegraphics[width=1.0\textwidth]{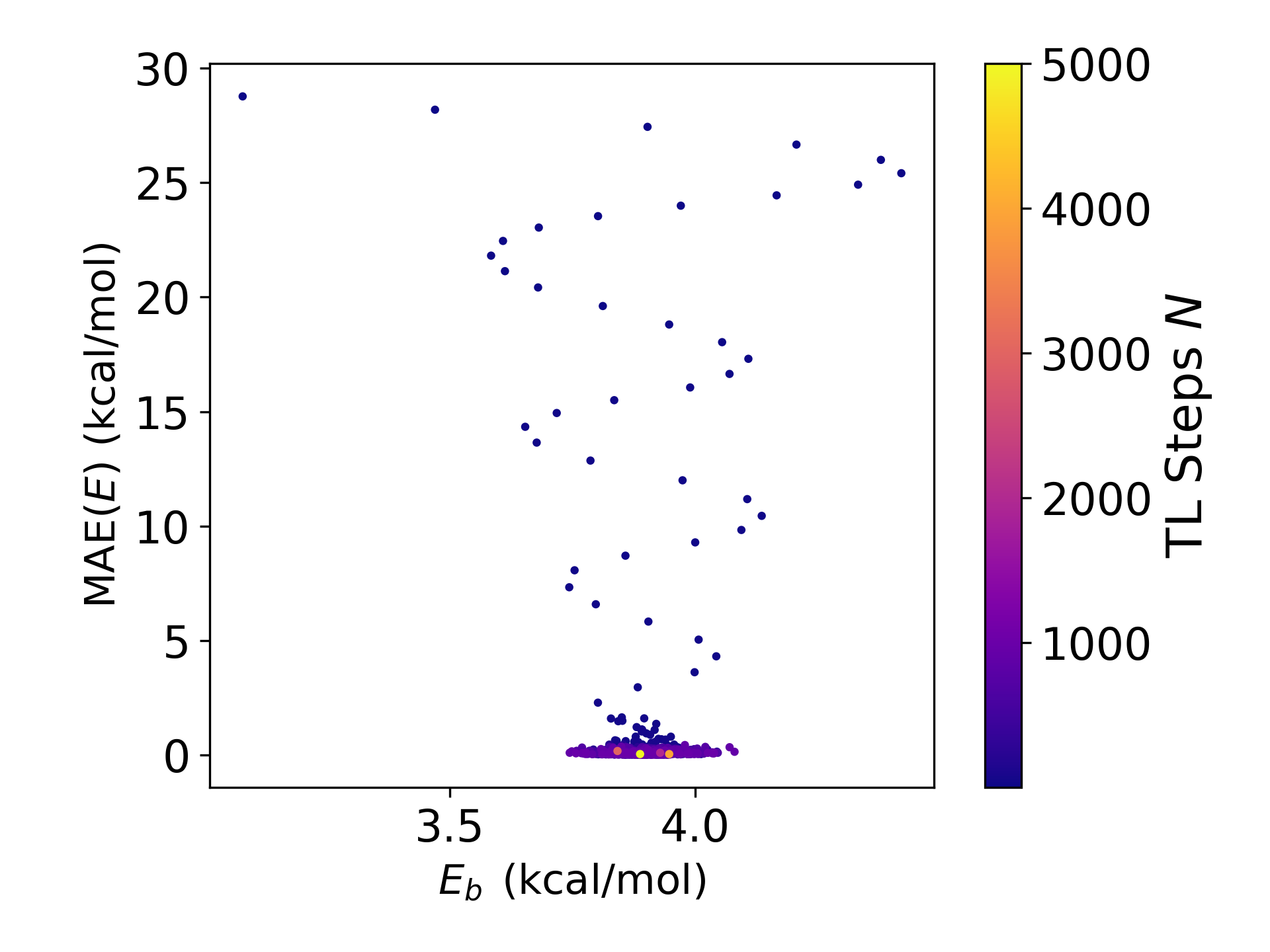}
    \caption{The energy barrier for hydrogen transfer in malonaldehyde
      as a function of the MAE($E$) on a separate test set for
      TL$_{\rm MP2}^{\rm CCSD(T)}$.}
    \label{sifig8:tl.mp2}
    \end{center}
\end{figure}

\begin{figure}[h!]
    \begin{center}
    \includegraphics[width=1.0\textwidth]{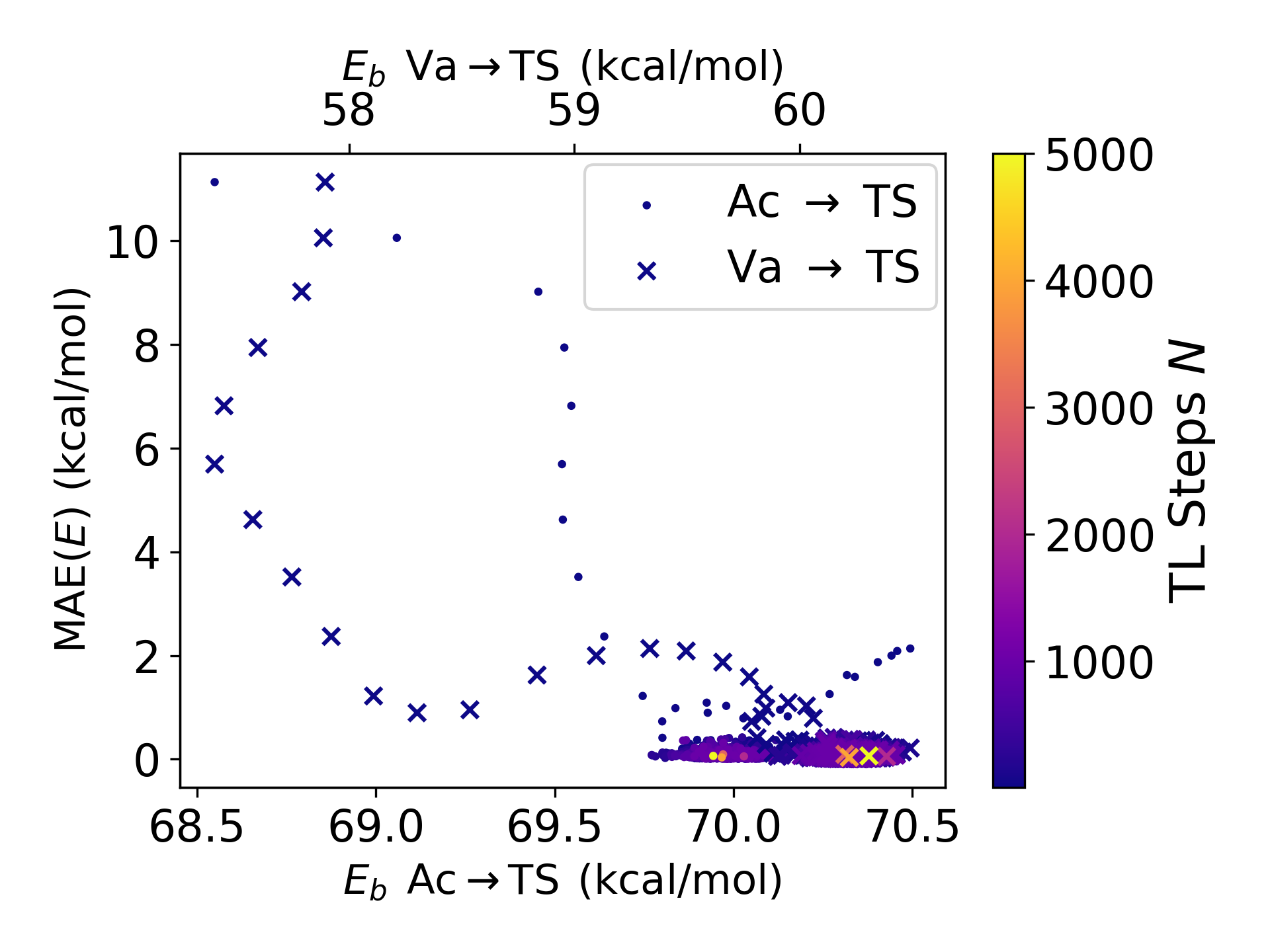}
    \caption{The energy barrier for the tautomerization reaction of
      acetaldehyde $\leftrightarrow$ vinyl alcohol (see
      Reference~\citenum{mm.atmos:2020}) as a function of the MAE($E$)
      on a separate test set for TL$_{\rm MP2}^{\rm CCSD(T)}$. See
      also Figure \ref{sifig11:tl.mp2.va-prop} for changes of essential
      properties along TL and Figure \ref{sifig12:tl.mp2.va-feature} for
      changes in the feature vectors.}
    \label{sifig9:tl.mp2.va}
    \end{center}
\end{figure}

\begin{figure}
    \begin{center}
    \includegraphics[width=0.8\textwidth]{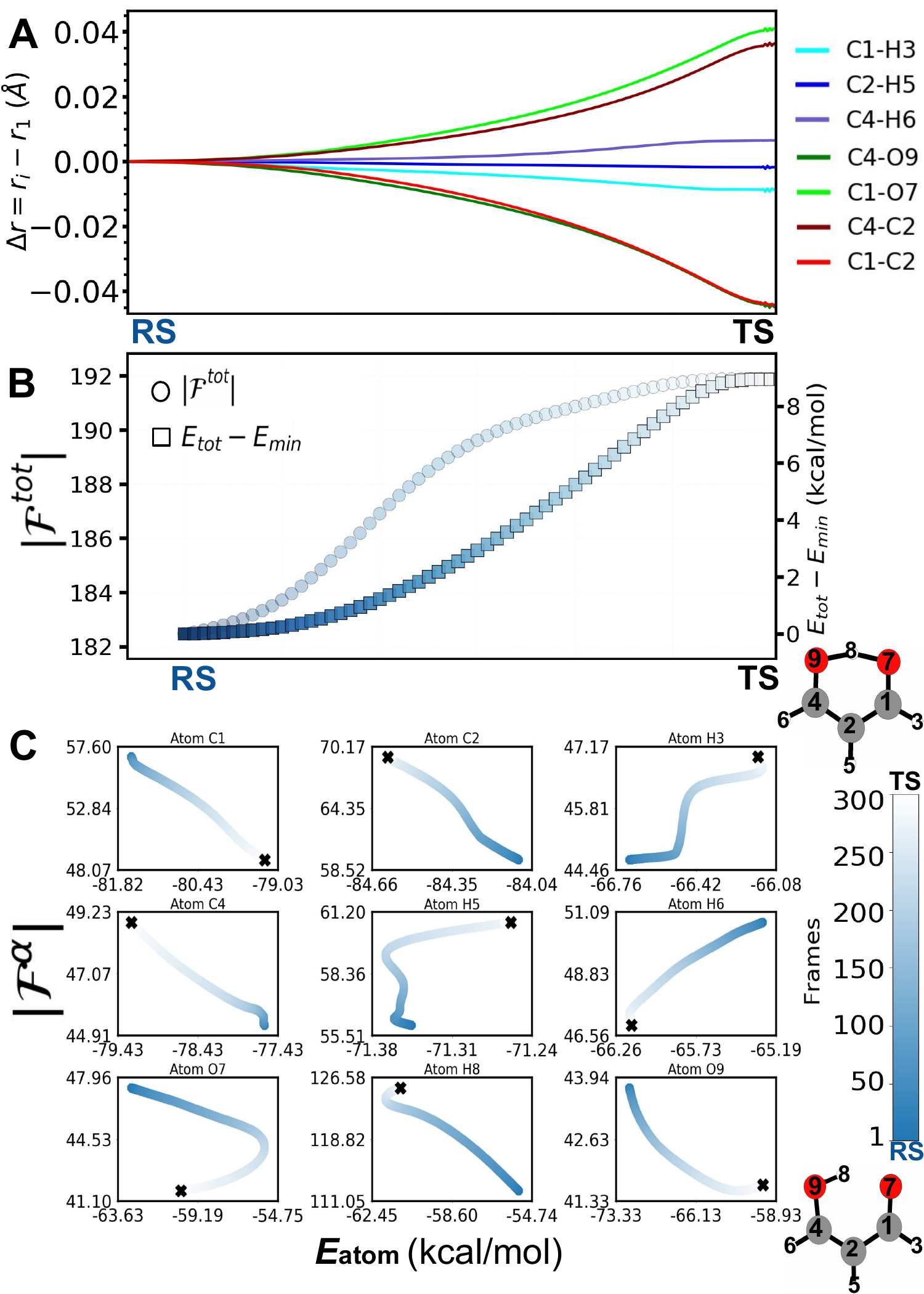}
    \caption{Relationship between the magnitude of the learned feature
      vectors $|\mathcal{F}|$ and the energies predicted by the HF
      NN-PES $(N = 1)$ along the MEP. Panel A: change for selected
      bond lengths relative to the RS. Panel B: total molecular
      feature magnitude $\mathcal{F}_{\rm tot}$(left $y-$axis) and the
      predicted total molecular energy (right $y-$axis) versus the
      progression from RS to TS. Panel C: Correlation between the
      per-atom feature vector magnitude $|\mathcal{F}^{\alpha}|$ and
      the corresponding predicted atomic energy contribution. The
      color bar encodes the geometry index along the hydrogen-transfer
      MEP, progressing from RS (index 1) towards the TS (index 300).}
    \label{sifig10:mep-feature}
    \end{center}
\end{figure}

\begin{figure}
    \begin{center}
    \includegraphics[width=1.0\textwidth]{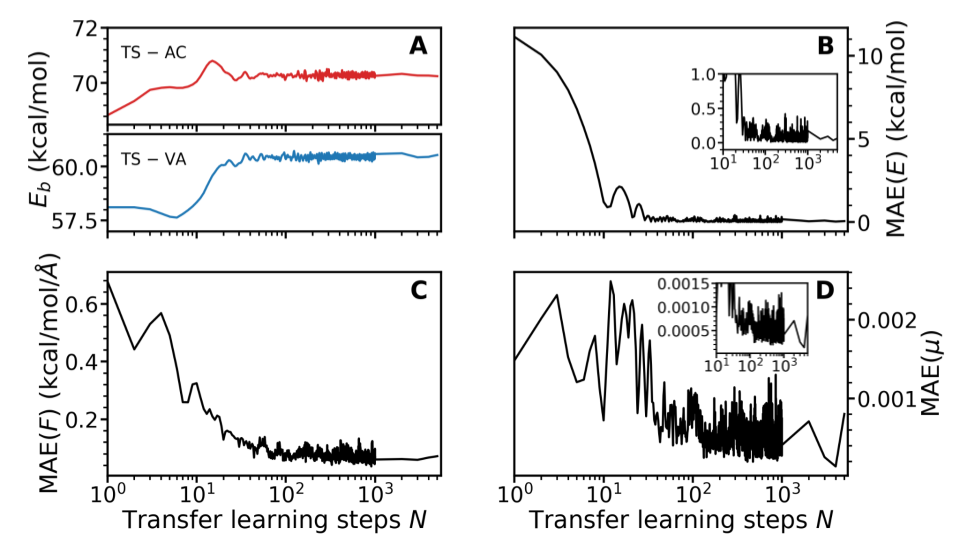}
    \caption{Comparison of $E_{\rm b}$, ${\rm MAE}(E)$, ${\rm
        MAE}(F)$, and ${\rm MAE}(\mu)$, along the TL$_{\rm MP2}^{\rm
        CCSD(T)}$. The $E_{\rm b}$ for both acetaldehyde (AC) and
      vinyl alcohol (VA) in red and blue in panel A, respectively,
      illustrates the learning of the barrier at $N \sim 20$. It is
      further evident from the convergence of the energy mean absolute
      error MAE($E$) at approximately $N = 10^{1.2}$. Note that for $N
      > 10^3$ only information in steps of $10^3$ is reported.}
    \label{sifig11:tl.mp2.va-prop}
    \end{center}
\end{figure}

\begin{figure}
    \begin{center}
    \includegraphics[width=1.0\textwidth]{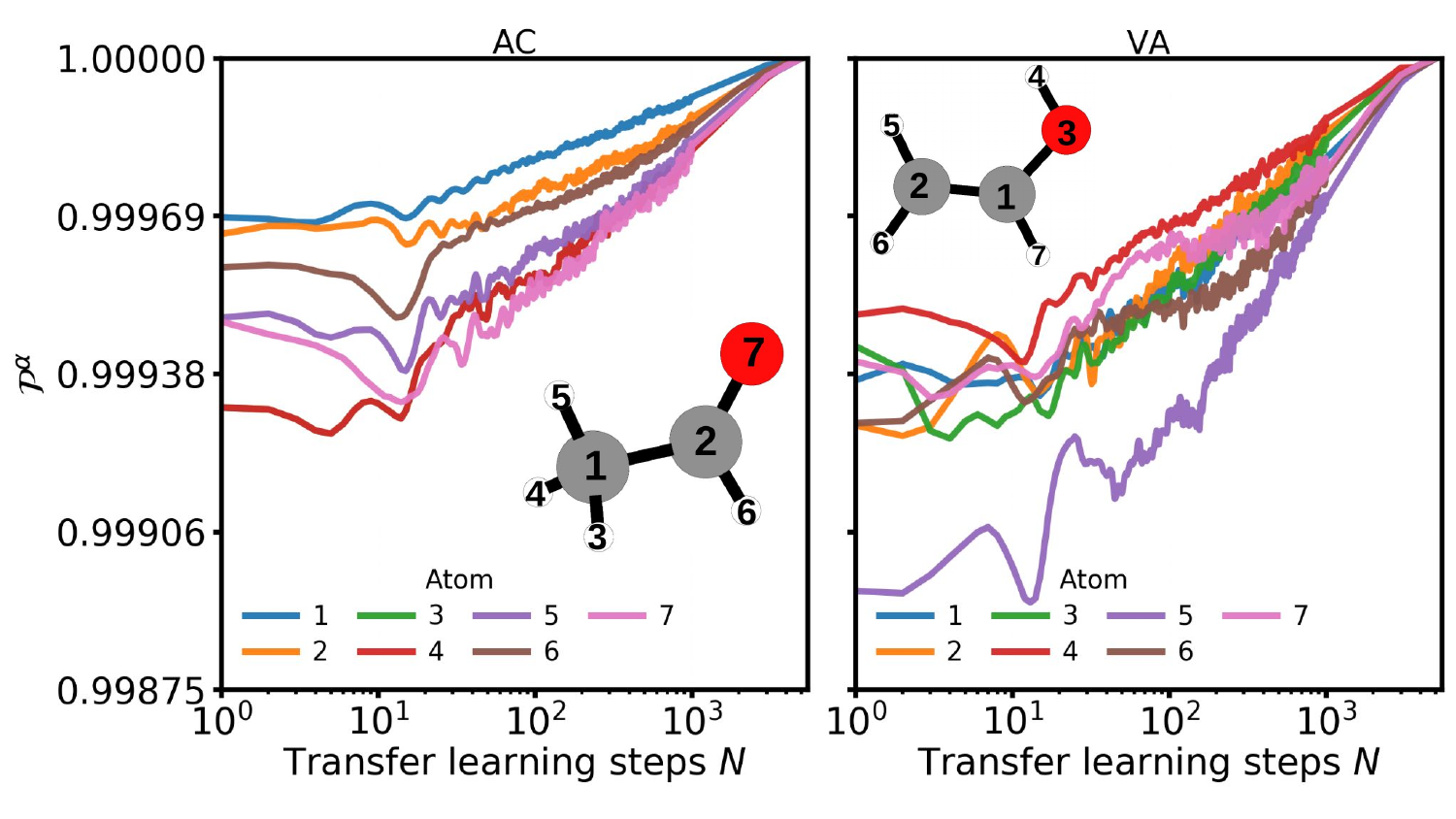}
    \caption{Scalar product $\mathcal{P}^{\alpha}$ of the atomic
      feature vectors $\mathcal{F}_{5}^{\alpha}$ in the last module
      $M=5$ of an optimized VA and AC geometry on the left and right,
      respectively. The scalar products were evaluated between $N$
      checkpoints along the TL steps and the final checkpoint
      ($N=5000$). Two-step learning is observed again. First, the
      features are slightly readjusted up to $N \sim 20$ by which the
      barrier height has been corrected (see Figure
      \ref{sifig9:tl.mp2.va}) and after that the features are refined
      to further improve the model.}
    \label{sifig12:tl.mp2.va-feature}
    \end{center}
\end{figure}

\begin{figure}[h!]
\centering \includegraphics[width=0.9\textwidth]{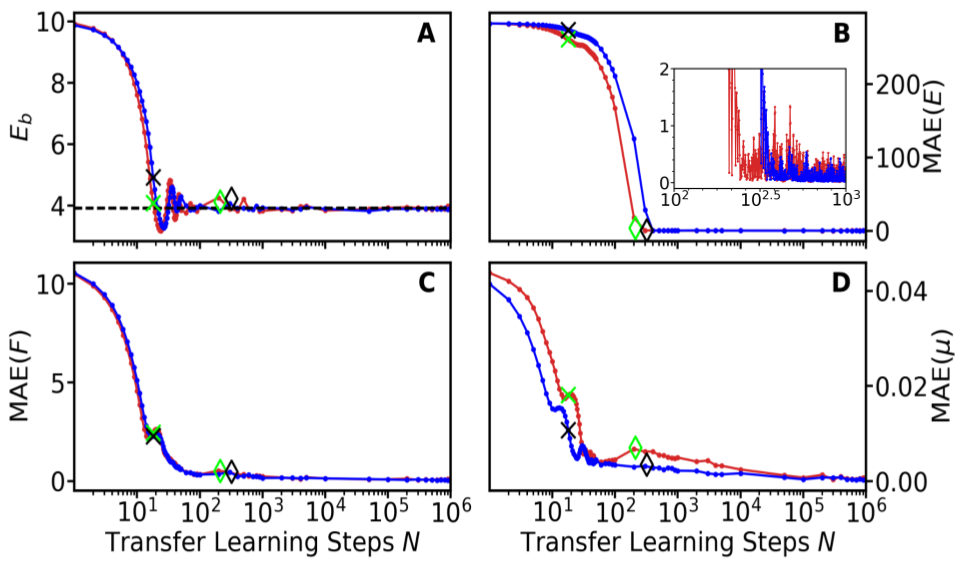}
\caption{Comparison of $E_{\rm b}$, ${\rm MAE}(E)$, ${\rm MAE}(F)$,
  and ${\rm MAE}(\mu)$, along the TL$_{\rm HF}^{\rm CCSD(T)}$ for
  $E_{\rm elec}$ = $\textbf{T}$ (red, green symbols) and $E_{\rm
    elec}$ = $\textbf{F}$ (blue, black symbols), respectively. The
  cross ($\times$) symbols mark checkpoint 18, which corresponds to
  the first dip in the M5 scalar product similarity of atom H7, the
  hydrogen atom involved in the transfer process, as shown by the
  first vertical dashed line in Figure~\ref{fig2:tl-features}.  This
  checkpoint also coincides with the stage at which the predicted
  H-transfer barrier reaches the correct energy range. The diamond
  ($\Diamond$) symbol marks the second dip in the H7 scalar-product
  similarity, occurring at checkpoint 212 for $E_{\rm
    elec}=\mathbf{T}$ and checkpoint 321 for $E_{\rm
    elec}=\mathbf{F}$, corresponding to the second vertical dashed
  line in Figure~\ref{fig2:tl-features}.}
\label{sifig13:no_elec_4}
\end{figure}

\begin{figure}[htbp]
\centering \includegraphics[width=1.00\textwidth, height =
  0.45\textheight]{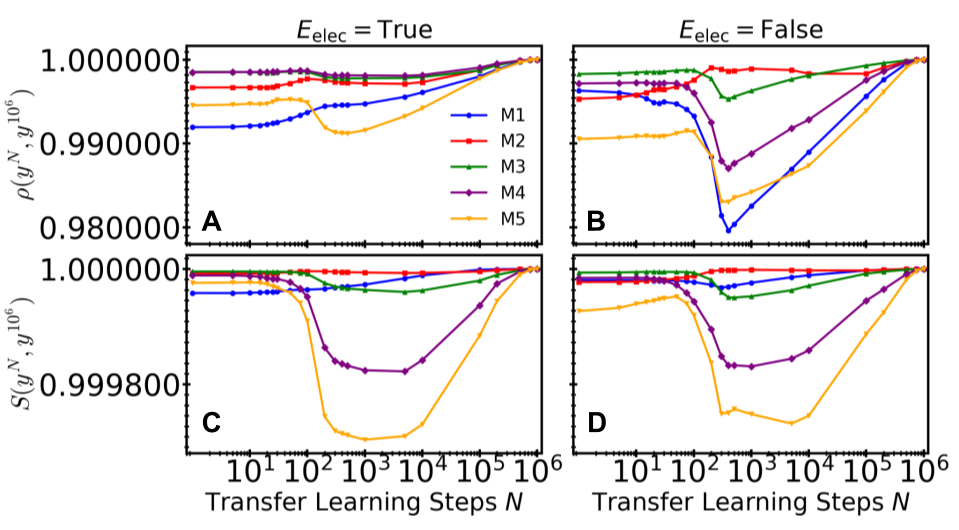}
\caption{The Spearman coefficient (Top) and cosine similarities
  (Bottom) over 500 snapshots for TL$_{\rm HF}^{\rm CCSD(T)}$ for all
  5 modules and with or without the electrostatic interaction included
  in the total NN-energy. The cosine similarities and Spearman
  coefficient were calculated between two upper triangular
  representative matrix based on Eq. \ref{matrix_b}. Where the reference
  checkpoint is checkpoint $10^6$.}
\label{sifig14:spear-cos-allmod}  
\end{figure}

\begin{figure}[h!]
\centering \includegraphics[width=1.05\textwidth,
  height=0.45\textheight]{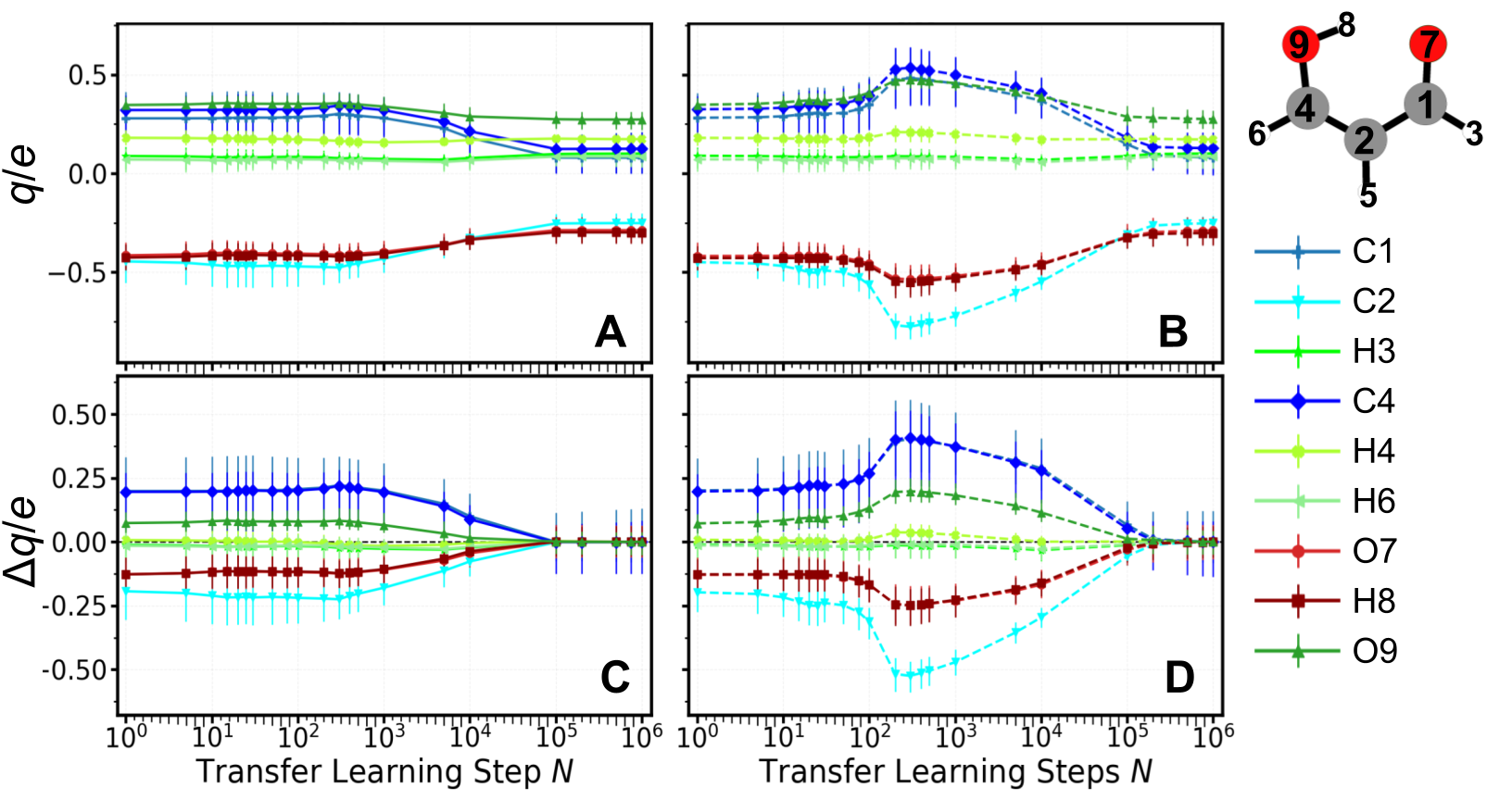}
\caption{Atomic charges $q_{a}$ in panels A and B and their difference
  from the charge at the last checkpoint $\Delta q_{a} = q_{a} -
  q^{1000000}_{a}$ in panels C and D versus TL steps (checkpoint) for
  TL$_{\rm HF}^{\rm CCSD(T)}$. Left column: $E_{\rm elec}= \bf{T}$;
  right column: $E_{\rm elec}= \bf{F}$. Each data point is an average
  over the 100 structures from the MD simulation, see Figure
  \ref{sifig3:no_elec_7}, together with their variance. Including or
  excluding $E_{\rm elec}$ leads to distinct variations in the partial
  charges. For $E_{\rm elec}= \bf{T}$, $q_{a}$ is either flat or
  hump-shaped, whereas for $E_{\rm elec}= \bf{F}$, it is either flat
  or sigmoidal.}
\label{sifig15:charges}    
\end{figure}

\begin{figure}[h!]
  \centering
  \includegraphics[width=1.0\textwidth]{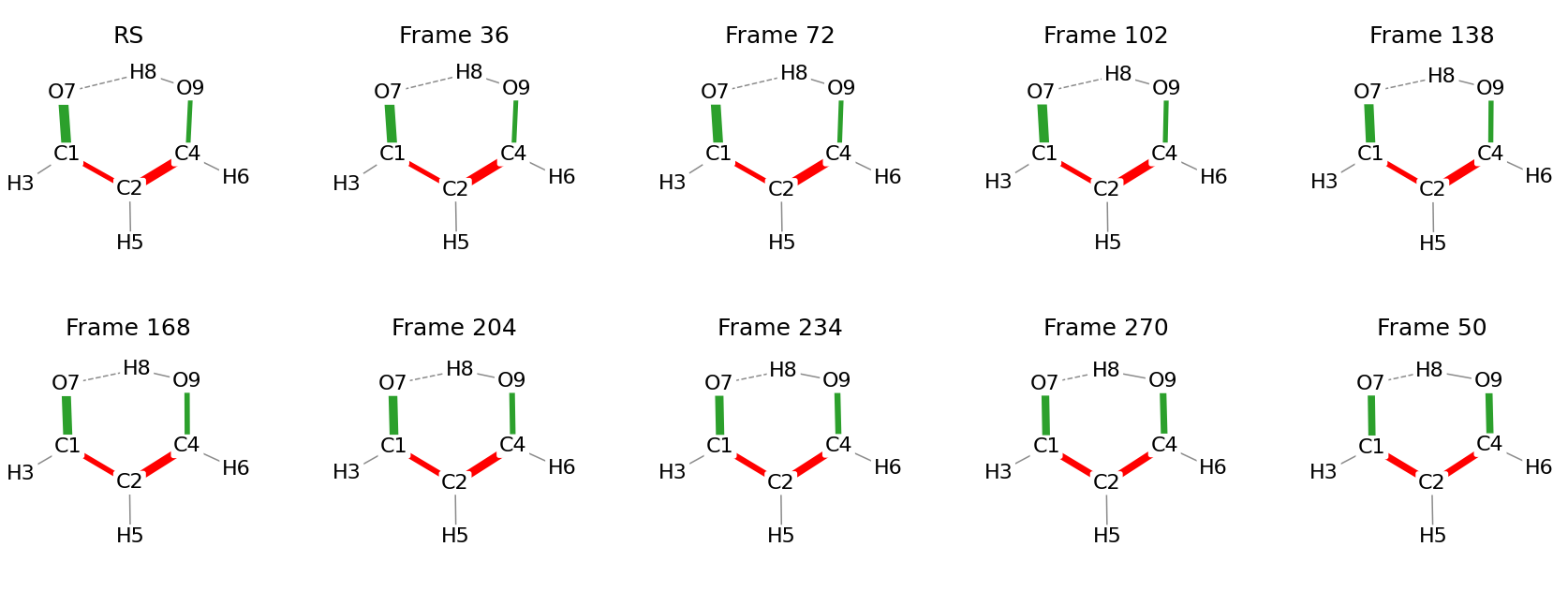}
\caption{The bond orders of the CC- and CO-bonds (green and red)
  represented through the width of the colored bars for 10 structures
  along the MEP. The switch between partial double-bonds (thick) to
  partial single-bonds (thin) and vice versa is clearly visible.}
\label{sifig16:wiberg}
\end{figure}

\begin{figure}[h!]
\centering
\includegraphics[width=1.0\textwidth]{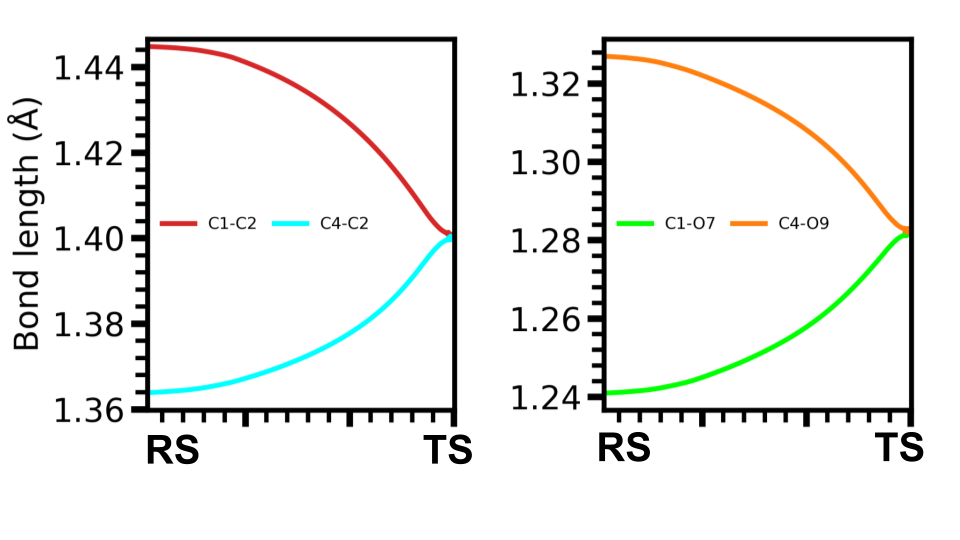}
\caption{Bondlength changes for the (left) CC- and (right) CO-bonds
  along the MEP.}
\label{sifig17:wiberg-bonds}
\end{figure}

\begin{figure}[h!]
\centering
\includegraphics[width=1.0\textwidth]{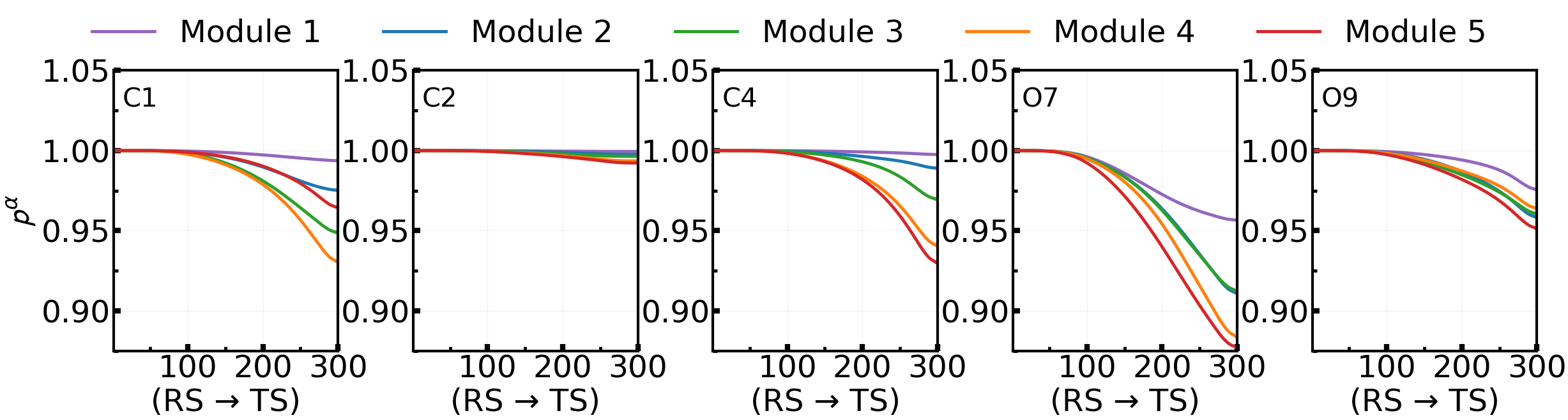}
\caption{Scalar product $\langle \mathcal{F}_{\rm RS}^\alpha,
  \mathcal{F}_i^\alpha \rangle$ with $\alpha= {{\rm C1,C2,C4,O7,O9}}$
  for feature vectors from modules M1 to M5.}
\label{sifig18:wiberg-features}
\end{figure}

\begin{figure}[h!]
\centering
\includegraphics[width=1.0\textwidth]{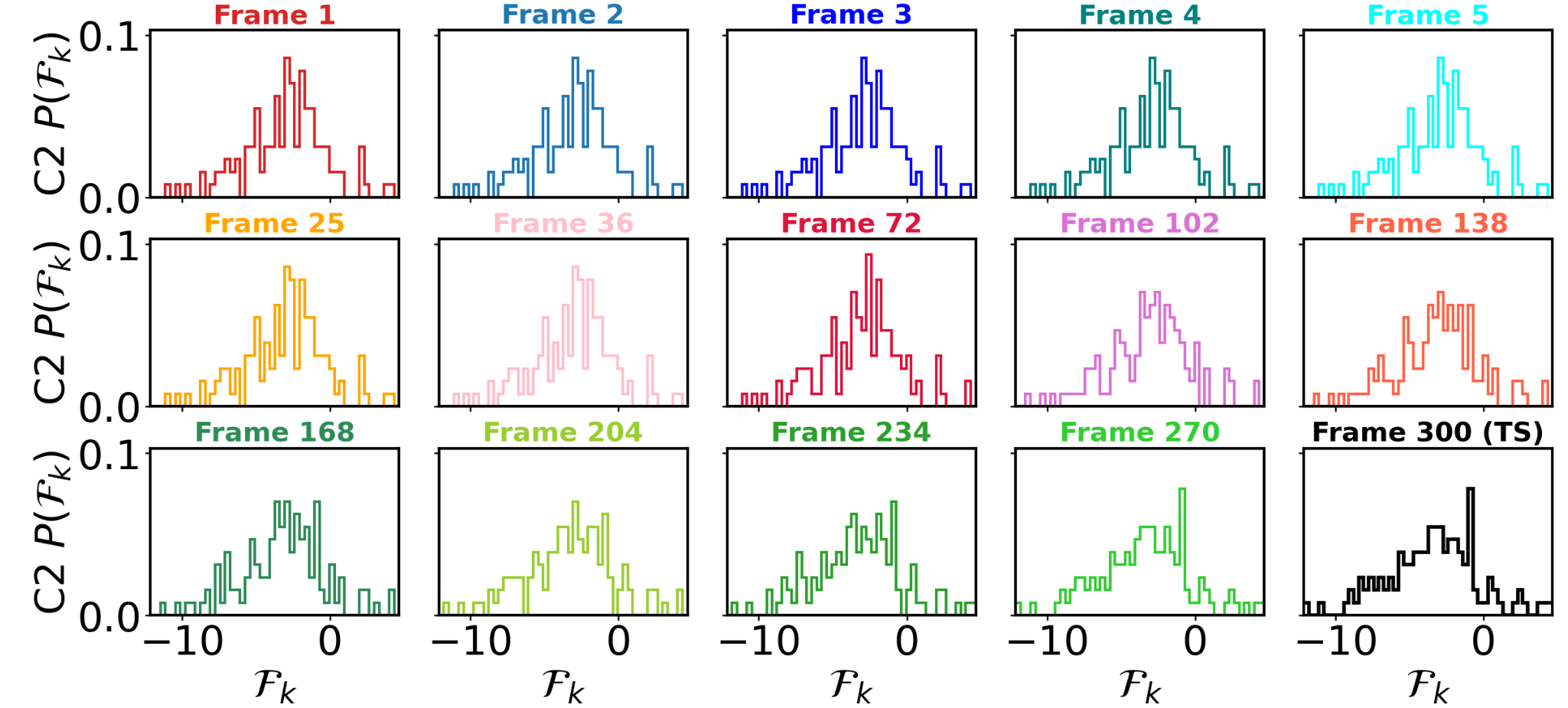}
\caption{Distribution of feature values $\mathcal{F}_i^{\rm C2}$ for
  atom C2 for module M5 along the MEP. First row: $i=1, 2, 3, 4, 5$;
  second row: $i = 25, 36, 72, 102, 138$, third row: $i = 168, 204,
  234, 270, 300$ where $i=300$ is the TS.}
\label{sifig19:wiberg-features-dist}
\end{figure}

\begin{figure}[h!]
\centering
\includegraphics[width=1.0\textwidth]{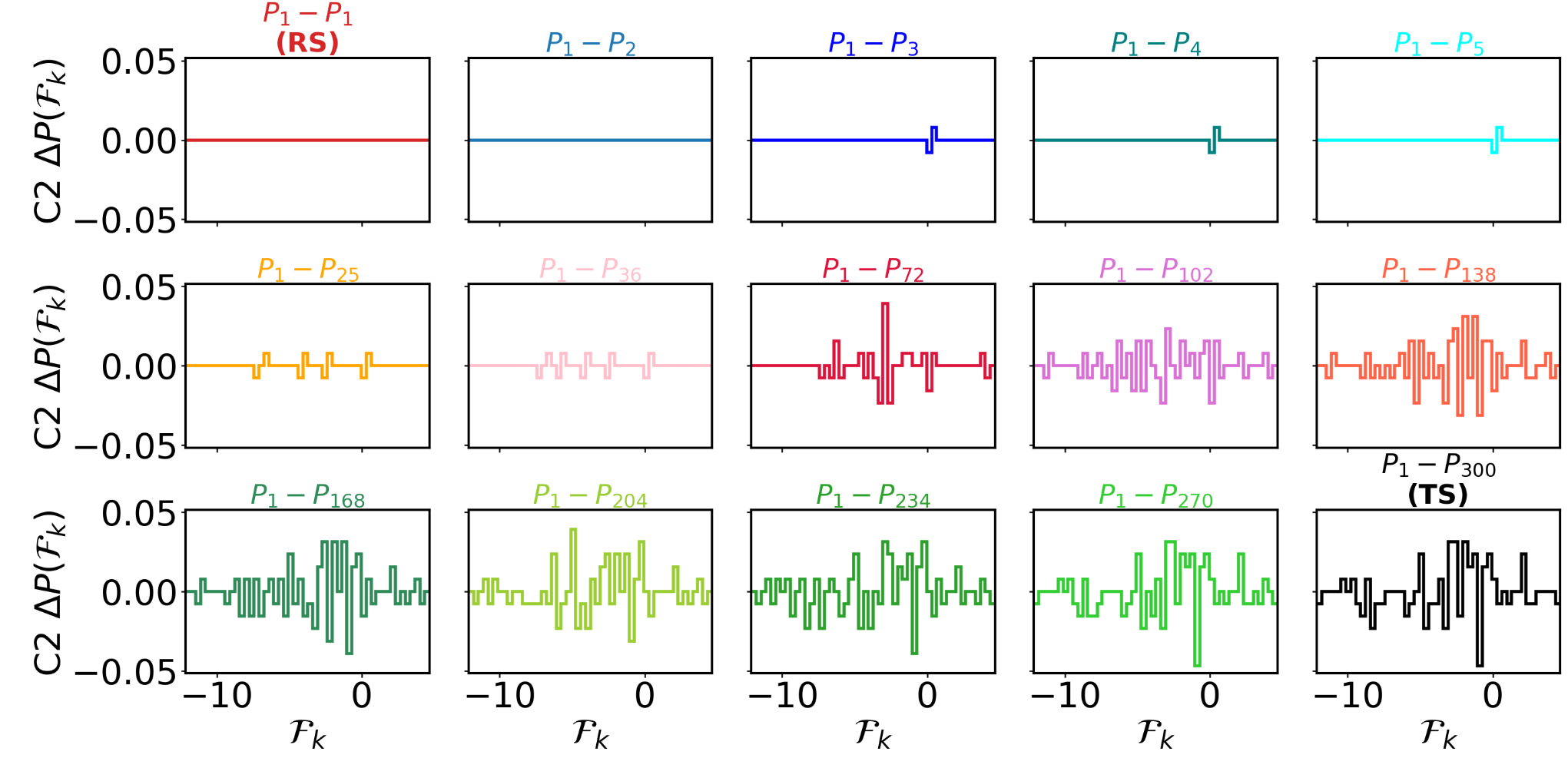}
\caption{Distribution of the feature difference $P(\Delta
  \mathcal{F^{\rm C2}}) = \mathcal{F}_{\rm RS}^{\rm C2} -
  \mathcal{F}_{\rm i}^{\rm C2}$ from Figure
  \ref{sifig19:wiberg-features-dist} for atom C2 and module M5 for
  structures along the MEP. First row: $i=1, 2, 3, 4, 5$; second row:
  $i = 25, 36, 72, 102, 138$, third row: $i = 168, 204, 234, 270, 300$
  where $i=300$ is the TS.}
\label{sifig20:wiberg-diff}
\end{figure}

\clearpage
\section{Feature Analysis for Normal Modes}
\begin{figure}[h!]
  \centering
  \includegraphics[width=0.8\textwidth]{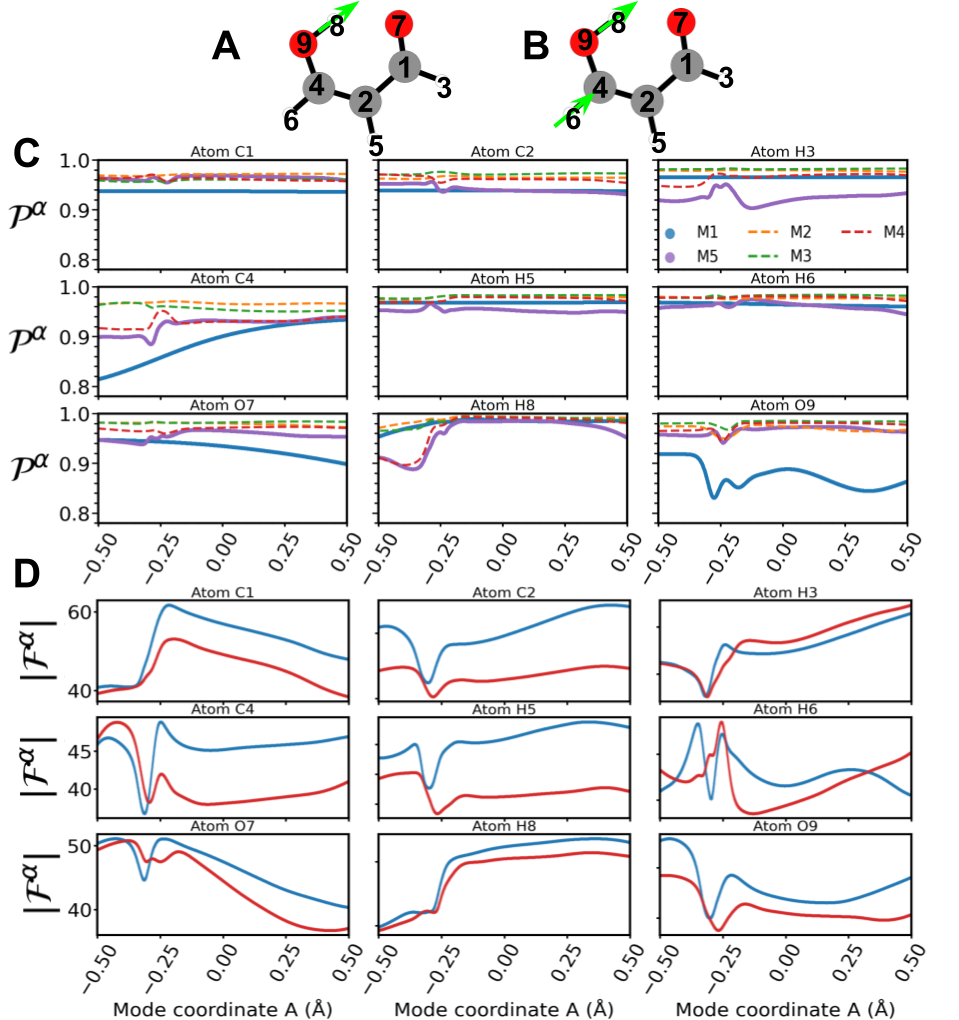}
\caption{Panels A and B: normal mode vectors (green arrows) for the OH
  stretch for $N = 1$ (HF) and $N = 10^6$ (CCSD(T)),
  respectively. Panel C: The scalar product $\mathcal{P}_i = \langle
  \mathcal{F}_{N = 1}^i, \mathcal{F}_{N = 10^6}^i \rangle$ for
  structure $i$ and corresponding feature vectors for $N = 1$ and $N =
  10^6$, respectively. The structures were generated by displacing the
  equilibrium geometry by $\pm 0.5$ \AA\/, using a step size of 0.001
  \AA\/. Panel D: the per atom norm of the feature vectors
  $|\mathcal{F}_{N = 1}|$ (blue) and $|\mathcal{F}_{N = 10^{6}}|$
  (red) along the OH normal modes illustrated in panel A and D
  determined from NN-PES corresponding to HF and CCSD(T),
  respectively.}
\label{sifig21:feature-nm}
\end{figure}

\begin{figure}[h!]
\centering
\includegraphics[width=1.0\textwidth]{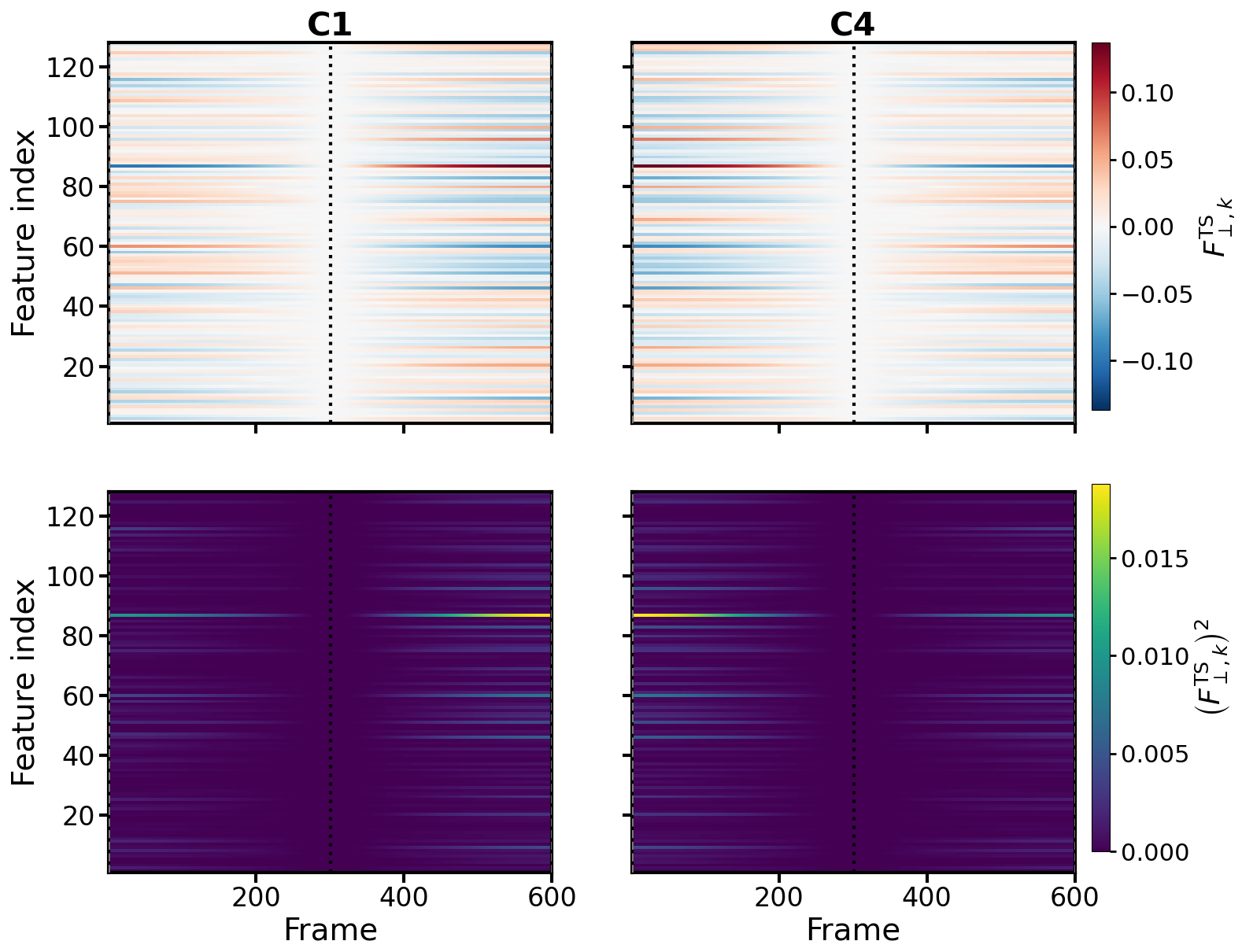}
\caption{Directional decomposition of the normalized 128-dimensional
  atomic feature representations relative to the transition state (TS)
  for atoms C1 (left) and C4 (right) along the full minimum energy
  path (MEP).  Frames 1, 300, and 600 correspond to the reactant state
  (RS), transition state (TS), and product state (PS), respectively.
  The top row shows the signed components of the perpendicular feature
  vector $\mathbf{\mathcal{F}}^{\alpha}_{\perp,k,S}$
  (Eq.~\ref{eq:feature_perpendicular}), which describe the deviation
  of the atomic representation from the TS reference direction in
  latent space.  Positive and negative values indicate opposite
  directions along the corresponding latent feature coordinates.  The
  bottom row shows the normalized squared contributions,
  $w_j^{\alpha}(S)$, of the individual feature channels to the total
  squared perpendicular magnitude.  Larger values identify feature
  channels contributing more strongly to the directional deviation
  from the TS representation.  For C1, feature 87 accounts for
  approximately 15\% of the total squared perpendicular deviation
  accumulated along the MEP, while the five highest-contributing
  features collectively account for approximately 30\%.}
\label{sifig22:perpendicular-features}
\end{figure}

\begin{figure}[h!]
    \begin{center}
    \includegraphics[width=0.75\textwidth]{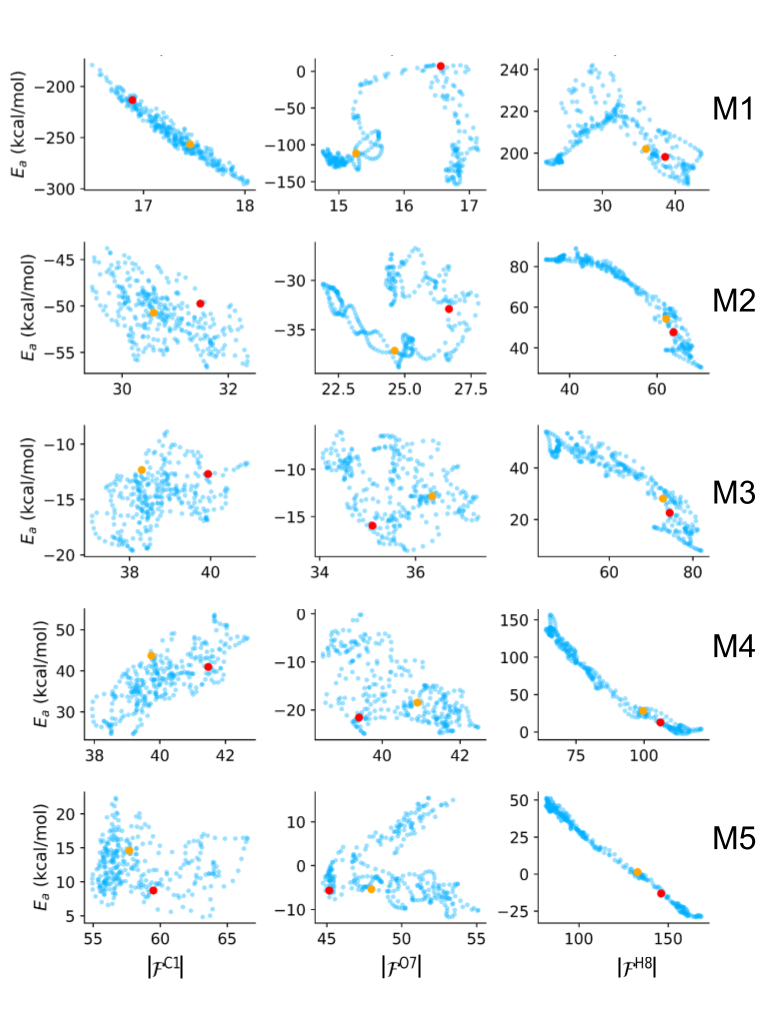}
    \caption{$E_a^{\alpha}$ dependence on feature magnitude ($x-$axis)
      for C1, O7, and H8 in modules M1 to M5 (top to bottom). Yellow
      and red dots mark the start ($t_0 = 3700$~fs) and the end
      ($t=4020$~fs) of the analyzed trajectory, respectively, which
      contains one H-transfer.}
    \label{sifig23:lae.vs.time2}
    \end{center}
\end{figure}

\begin{figure}[h!]
    \begin{center}
    \includegraphics[width=1.0\textwidth]{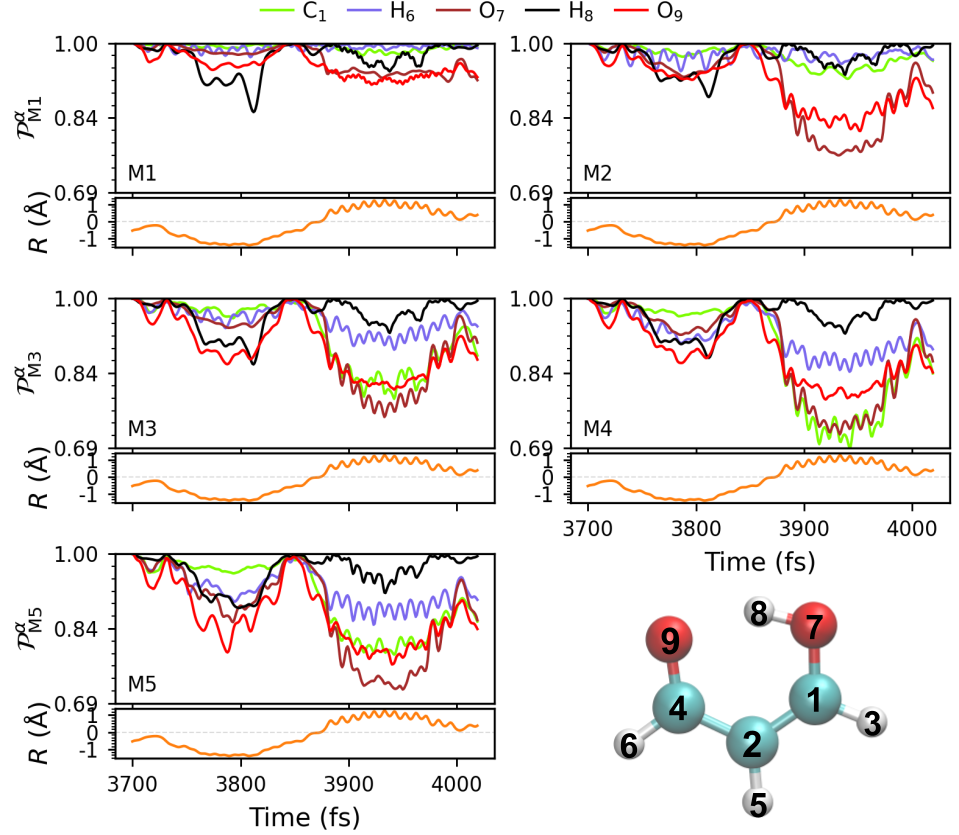}
    \caption{ Scalar product
      $\langle \mathcal{F}^{\alpha}(t_0),\mathcal{F}^{\alpha}(t)
      \rangle$ between feature vectors of the reference structure
      (chosen to be at $t_0 = 3700$~fs) and the instantaneous
      structure $(t > t_0)$ along the trajectory for one proton
      transfer reaction. Modules M1 to M5 as labelled. The blue trace
      $R(t) = d({\rm H}8, {\rm O}7) - d({\rm H}8, {\rm O}9)$. Traces
      for atoms with negligible deviation of the scalar product from 1
      (parallel feature vectors) were omitted for clarity. Full figure
      corresponding to Figure \ref{fig6:md.features}}
    \label{sifig24:dp_vs_time}
    \end{center}
\end{figure}

\begin{figure}[h!]
    \begin{center}
    \includegraphics[width=1.0\textwidth]{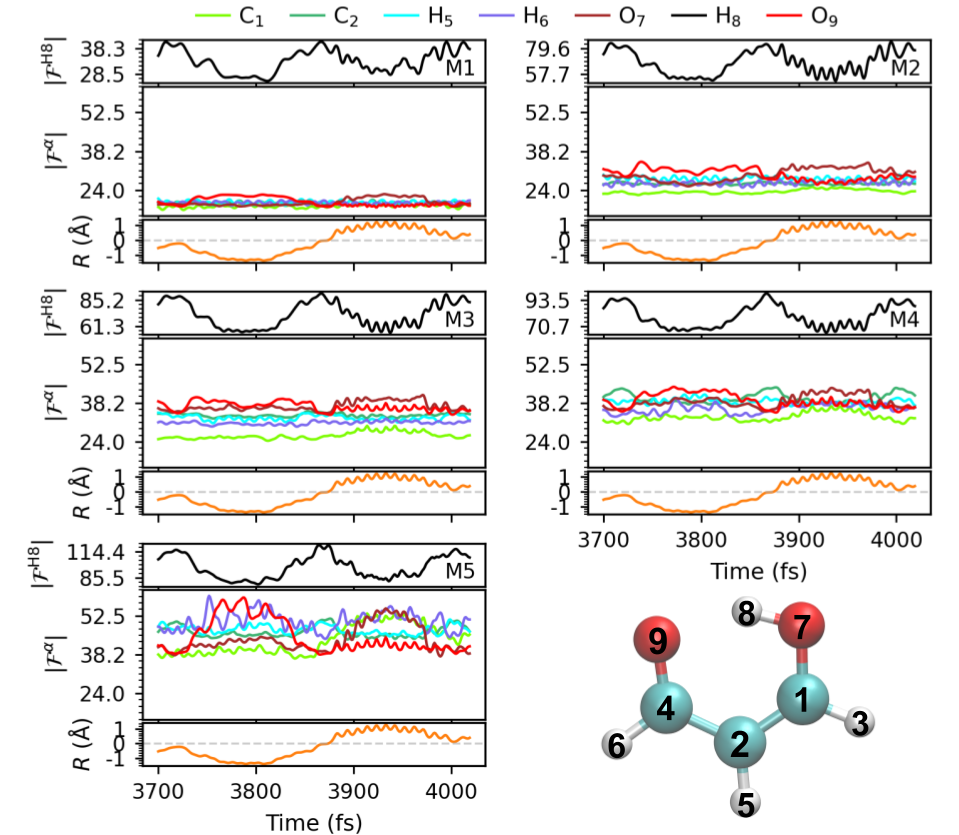}
    \caption{Magnitude of
      atomic feature vectors as a function of simulation time for one
      proton transfer reaction. Results are reported for modules M1 to
      M5 as labelled. For each module the top panel reports the
      magnitude of the feature vector for the transferring H8 (black),
      the large middle panel the magnitudes for the remaining
      non-symmetry equivalent atoms (H3 and C4 were excluded), and the
      bottom panel shows the progression coordinate $R(t)$ (identical
      for all panels).}
    \label{sifig25:mag.vs.time}
    \end{center}
\end{figure}

\begin{figure}[h!]
    \begin{center} \includegraphics[width=1.0\textwidth]{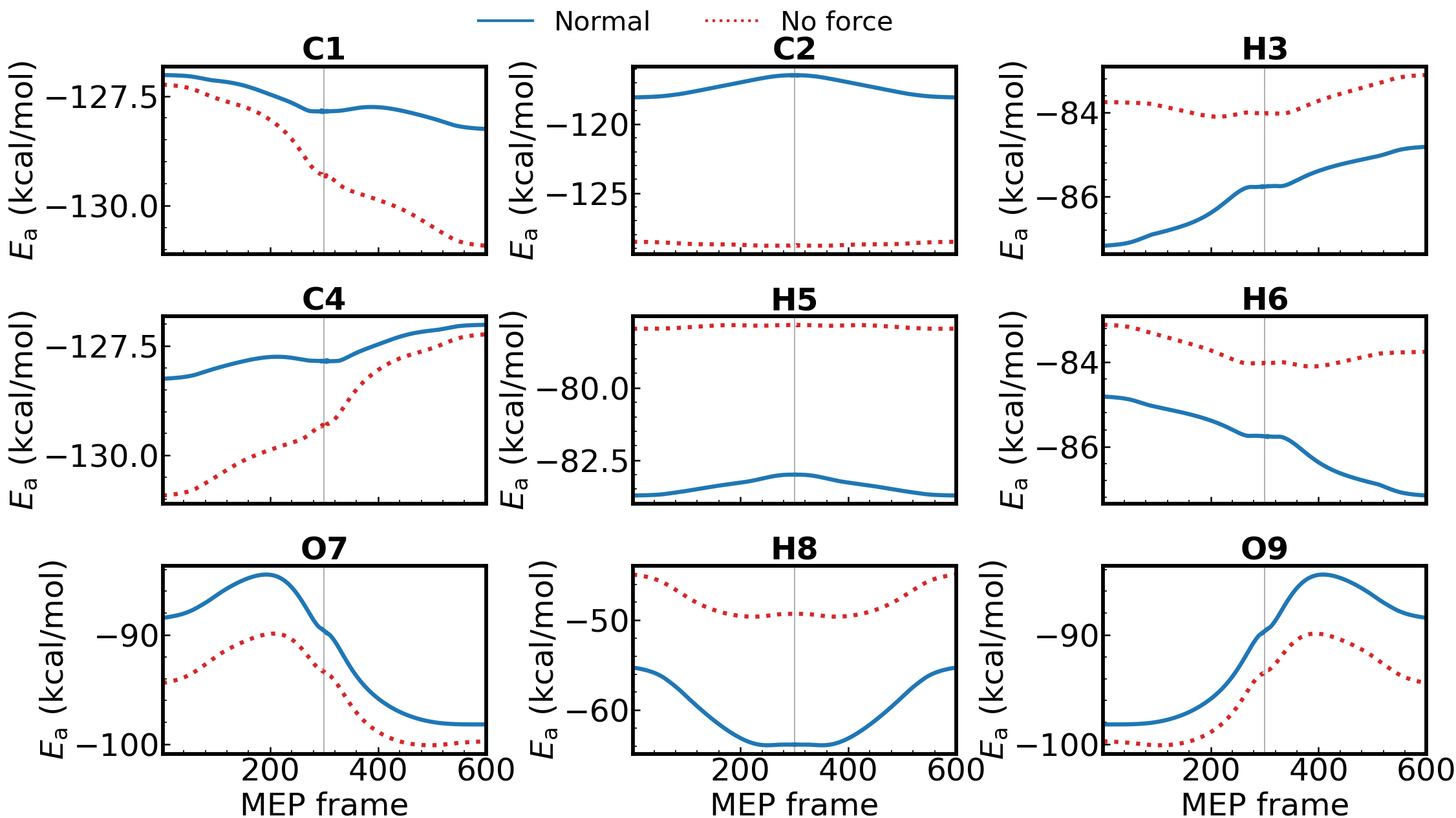} \caption{Atomic
    energy contributions for all atoms along the MEP from training,
    including (blue) and excluding (red) forces in the loss
    function. The overall behavior for all atoms except for H3 and H6
    is comparable, whereas the magnitudes can differ by up to 10
    kcal/mol. Both trained models are of equal
    quality.}
\label{sifig26:aec-mep}
\end{center}
\end{figure}

\begin{figure}[h!]
    \begin{center} \includegraphics[width=1.0\textwidth]{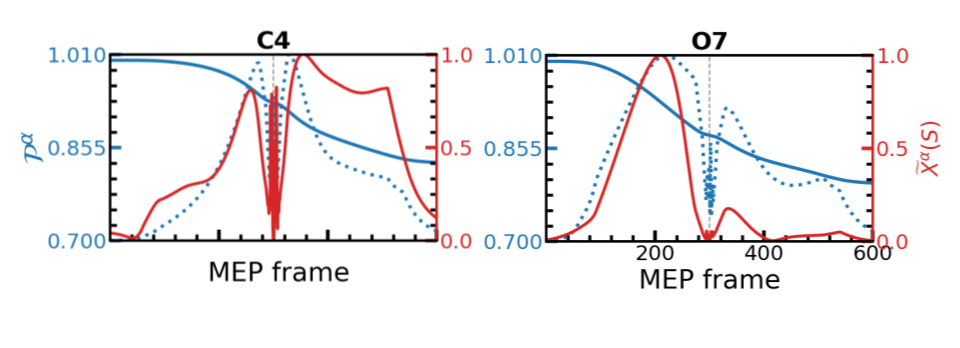} \caption{Per-atom
    scalar products $\mathcal{P}^{\alpha} = \langle \mathcal{F}_{\rm
    ref}^{\alpha}, \mathcal{F}_i^{\alpha} \rangle$ for $\alpha =
    {\rm{C4,O7}}$ (solid blue lines). The solid red line reports the
    total force acting on the atom along the MEP and the dotted blue
    line is the first derivative of $\mathcal{P}^{\alpha}$. It is
    found that the shapes and location of the maxima of the first
    derivative of $\mathcal{P}^{\alpha}$ traces the total
    force.}
\label{sifig27:feature-force}
\end{center}
\end{figure}

{\it Normal Modes:} Another well-defined perturbation of a molecular
structure occurs along normal mode vectors of molecular
vibrations. For this, the OH-stretching vibration (Figures
\ref{sifig21:feature-nm}A/B) with frequencies of 3875.3 cm$^{-1}$ and
3262.0 cm$^{-1}$ for $N=1$ and $N=10^6$ (HF and CCSD(T)),
respectively, was considered. Figure~\ref{sifig21:feature-nm}C reports the
directional similarity between feature vectors through their scalar
(dot) product evaluated along the vibration generated on the HF
NN-PES. Because the feature vectors are extracted from identical
geometries, the scalar product is expected to remain close to unity
throughout the normal-mode conformational space. However, the feature
space also encodes additional information, such as energies, forces,
partial charges, and dipoles. Consequently, small deviations from
unity are expected and are indeed observed in
Figure~\ref{sifig21:feature-nm}C.\\

\noindent
To further probe these additional contributions encoded in feature
space, the norm of the atomic feature vectors along the OH normal-mode
trajectory was evaluated. Figure~\ref{sifig21:feature-nm}D shows the norms
of the feature vectors. With respect to the equilibrium position,
$|\mathcal{F}^{\alpha}|$ change in a non-symmetric fashion. For
elongations and $N=1$ (blue), $|\mathcal{F}^{\alpha}|$ monotonically
in- or decreases except for H6; H5, H8, and O9 only deviate from
monotony towards the very end of the path. For $N = 10^6$ (red), the
in- or decrease is monotonic over wide elongations. For compression,
all traces are considerably more variable. One possible interpretation
is that describing changes in the chemistry for compressed bonds
requires more diverse adjustments than capturing the breaking bond,
which involves depletion of the electron density between the
participating atoms.\\

\clearpage
\section*{Directional decomposition of atomic features}
Along the MEP for H-transfer in Malonaldehyde, the scalar product of
the feature $\mathcal{F}^{\alpha}_{k,RS}$ and the structures along the
MEP $\mathbf{\mathcal{F}}^{\alpha}_{k,S}$, $k \in \{1,\ldots,128\}$,
for atoms ($\alpha$) describe the angular displacement of the
vector. The scalar product between these two vectors is
\begin{equation}
    \mathbf{\mathcal{F}}^{\alpha}_{k,RS} \cdot \mathbf{\mathcal{F}}^{\alpha}_{k,S} = c^{\alpha}_{RS,S} =\cos{\theta}.
\end{equation}
The vectors can be decomposed into parallel
$\mathbf{\mathcal{F}}^{\alpha}_{\parallel,k,RS}$ and perpendicular
$\mathbf{\mathcal{F}}^{\alpha}_{\perp,k,RS}$ part such that
\begin{equation}
\mathbf{\mathcal{F}}^{\alpha}_{k,S}
= \mathbf{\mathcal{F}}^{\alpha}_{\parallel,k,RS}
+ \mathbf{\mathcal{F}}^{\alpha}_{\perp,k,RS}
\label{eq:feature_decomposition}
\end{equation}

\begin{equation}
\mathbf{\mathcal{F}}^{\alpha}_{\parallel,k,RS}
= c^{\alpha}_{RS,S}\mathbf{\mathcal{F}}^{\alpha}_{k,RS}
\label{eq:feature_parallel}
\end{equation}

\begin{equation}
\mathbf{\mathcal{F}}^{\alpha}_{\perp,k,S}
= \mathbf{\mathcal{F}}^{\alpha}_{k,S}
- c^{\alpha}_{RS,S}\mathbf{\mathcal{F}}^{\alpha}_{k,RS}
\label{eq:feature_perpendicular}
\end{equation}

\noindent
The perpendicular component isolates the part of the change in the
latent feature representation along the MEP that is orthogonal to the
RS reference direction. Analysis of the
$\mathbf{\mathcal{F}}^{\alpha}_{\perp,k,RS}$ quantifies the departure
from the original RS direction in latent space as the geometry evolves
from RS to TS and subsequently to PS. To further quantify the relative
importance of each latent channel in the directional deviation, the
squared perpendicular component is normalized by the total squared
magnitude of the perpendicular vector,

\begin{equation}
w_{i,s,k}^{\mathrm{RS}}
=
\frac{
\left(F_{\perp,K,S}^{\alpha} \right)^2
}{
\displaystyle\sum_{j=1}^{128}
\left(F_{\perp,k,S}^{\alpha}\right)^2
}.
\end{equation}

\clearpage

\bibliography{references}
\end{document}